\documentclass[
reprint,
amsmath,
amssymb,
aps,
pre,
floatfix,
raggedbottom,
]{revtex4-2}
\usepackage{xcolor}
\newcommand{\old}[1]{#1} 
\usepackage{graphicx}      
\usepackage{dcolumn}       

\usepackage{bm}            
\usepackage{siunitx}
\usepackage{balance}       
\usepackage{lineno}        
\usepackage{tikz}
\usepackage{algorithm}
\usepackage{algorithmicx}
\usepackage{algpseudocode}
\usepackage{amsmath}
\usepackage{hyperref}
 
\begin{document}
\preprint{APS/123-QED}
\title{Droplet Morphology on Textured Substrates using \\ Unsupervised Representation Learning}
\author{Hisay Lama}
\email{h.lama@imperial.ac.uk}
\author{Jo\~ao T. Cabral}
\email{j.cabral@imperial.ac.uk}
\affiliation{Department of Chemical Engineering, Imperial College London, London SW7 2AZ, United Kingdom}
\date{\today}
\begin{abstract}
The footprint of a sessile droplet on a textured substrate departs from a circle, and this departure carries information about the chemical nature and topography of the substrate. Footprints are typically described by geometric descriptors that assume a given shape family, from circular to polygonal. Here, starting from a general Fourier representation of the contact line, we use unsupervised representation learning to identify the relevant droplet shape variables, without prior assumptions. Footprints are represented by the mean contact-line radius and Fourier-mode amplitudes about the area centroid, and this representation is further compressed to a reduced latent space using a variational autoencoder (VAE). As expected for circular and elliptical footprints, the two latent coordinates correlate with footprint size and elongation. For a mixed set of synthetic shape classes, two VAE variables reconstruct the footprints much more accurately than two
PCA components, but this advantage requires footprints that resemble the training set. A VAE trained only on simulated circles and ellipses reproduces the contours of droplets on uniaxially wrinkled substrates, and when paired with Gaussian-process regression on the encoded experimental footprints, its coordinates recover their morphology diagram as a function of wrinkle amplitude and intrinsic contact angle. This approach thus identifies the shape variables required to describe a set of footprints, and it is most useful when these variables are not known in advance, as on patterned, chemically heterogeneous or biological surfaces.
\end{abstract}
\maketitle
\section{Introduction}
Droplets on textured surfaces adopt footprints from circles to elongated and polygonal shapes, which reflect the structure and heterogeneity of the surface~\cite{de1985wetting,bonn2009wetting, mondal2023physics, lou2022polygonal,wu2025unveiling}. Understanding and controlling wetting matters in contexts from agrochemical spraying~\cite{yao2014spray,gart2015droplet} and inkjet printing~\cite{lohse2022fundamental} to self-cleaning and antifogging coatings~\cite{perumanath2023contaminant,shi2022effective}, the transmission of respiratory droplets~\cite{lu2024droplet}, and the drying of biological and other complex fluids~\cite{lama2020modulation,mondal2023physics}. In all of these settings, the underlying surface texture distorts the contact line, and theories of contact-line elasticity and depinning describe this deformation through the angular modes of the contact line~\cite{joanny1984model,robbins1987contact,rosso2001origin,moulinet2002roughness}. On a model textured surface such as a surface with uniaxial wrinkles, these deformations elongate the footprint to an extent set by the wrinkle amplitude and the intrinsic contact angle~\cite{chung2007anisotropic,kusumaatmaja2008anisotropic,lama2025iso}. This raises a practical question: can the shape variables of a footprint be found directly from its contact line, without choosing them in advance, and do they capture how the elongation depends on the wrinkle amplitude and the contact angle? One promising route is machine learning, which increasingly extracts physical information from complex data in condensed matter physics and fluid mechanics~\cite{carleo2019machine,mehta2019high,brunton2020machine,iten2020discovering}. In particular, unsupervised methods, such as principal component analysis (PCA) and variational autoencoders (VAEs), have identified phases and phase transitions in spin systems~\cite{carrasquilla2017machine,wang2016discovering,wetzel2017unsupervised}. They offer a route to low-dimensional representations learned directly from data. However, applying these methods directly to raw contours is not straightforward. A footprint of a droplet extracted from a top-view image is a closed planar curve, $\Gamma=\{(x,y)\}$, whose Cartesian description changes under translation and rotation, although the morphology does not. Without removing these extrinsic variations, unsupervised methods can learn position and orientation instead of shape. Invariant shape descriptors, such as Hu's moments~\cite{hu1962visual} and Fourier descriptors of closed contours~\cite{zahn1972fourier,persoon1977shape,kuhl1982elliptic}, eliminate this issue. Fourier descriptors are particularly well suited to contact lines because their angular modes correspond directly to the deformation modes of contact-line theories. They have also been combined with autoencoders to compress simulated droplet contours~\cite{durve2024droplet}.\par
Here we combine a Fourier descriptor with unsupervised learning to find the shape variables of droplet footprints. First, each contour is expanded in Fourier modes about its area centroid. Discarding position and orientation leaves a compact descriptor of mode amplitudes describing the droplet footprint morphology. Second, PCA and a VAE compress this descriptor to a few latent variables, allowing us to test whether the shape-space is linear and when a nonlinear map is needed. We first benchmark both methods on a controlled dataset of $12\,000$ synthetic footprints spanning five classes (circles, ellipses, triangles, squares and multimode shapes), where the underlying shape variables are known. In this test, the latent dimension of the VAE counts the shape variables, whereas PCA counts the linear dimension of the whole dataset. We then train both methods on synthetic circles and ellipses only, and encode the experimental footprints of water droplets on uniaxially wrinkled substrates of known wrinkle amplitude and contact angle~\cite{lama2025iso}, which elongate along the wrinkles~\cite{chung2007anisotropic,kusumaatmaja2008anisotropic,gleiche2000nanoscopic}. No experimental footprint enters the training. Two variables suffice: the size coordinate follows the spherical-cap geometry of wetting, and the elongation coordinate reproduces the measured morphology diagram. For strongly elongated, capsule-like footprints, the VAE still captures this curved family with two variables and generates realistic contours, whereas PCA performs comparably only within a single family of small deformations.
\begin{figure*}[tp]
\centering
{\includegraphics[width=\textwidth]{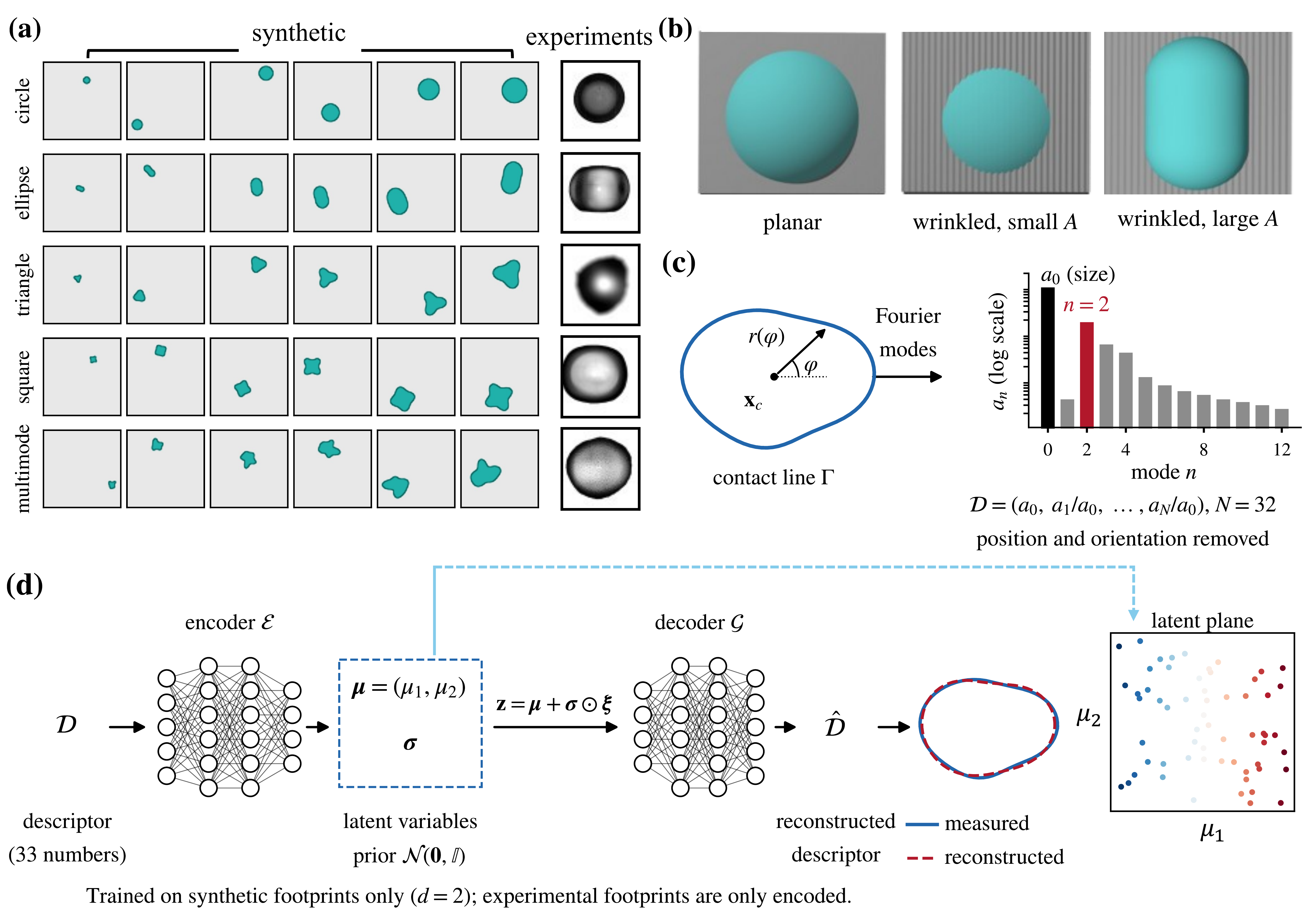}}
\caption{Footprint data and method. (a)~Synthetic footprints of five classes, at random position and orientation, and experimental footprints of similar shape. (b)~Schematic of representative droplets on planar and wrinkled substrates of amplitude $A$. (c)~The contact line $\Gamma$, $r(\varphi)$ about the centroid $\mathbf{x}_c$, is reduced to the Fourier descriptor $\mathcal{D}$ (size and shape only). (d)~VAE: the encoder $\mathcal{E}$ maps $\mathcal{D}$ to $(\boldsymbol{\mu},\boldsymbol{\sigma})$; the decoder $\mathcal{G}$ maps $\mathbf{z}$ to $\hat{\mathcal{D}}$ and hence a contour [Eq.~\eqref{eq:decoded_contour}]. Training uses synthetic footprints only.}
\label{fig1}
\end{figure*}
\section{Datasets: experimental and synthetic}
Each droplet footprint is characterised by its contact line. This is a closed planar contour that carries the morphology of interest, including deformation, local curvature and substrate-imposed irregularity. We use experimental and synthetic data.
\subsection{Experimental sessile droplet data} 
\label{sec:exp_data}
Our experimental dataset comprises brightfield microscopy images $\mathbf{I}\in\mathbb{R}^{H\times W}$, where $H$ and $W$ are the image height and width in pixels. Each image displays the top view of a sessile droplet on a microwrinkled surface of varying surface topography. The contact lines trace a range of morphologies, from circular and elliptical to square-like and oscillatory contours (examples in the last column of Fig.~\ref{fig1}(a)-(b)). Liquids with a surface tension $72~\mathrm{mN/m}$ were deposited onto substrates spanning a range of intrinsic wettabilities and wrinkled surface morphologies~\cite{bowden1998spontaneous,cerda2003geometry}. Young contact angles, which characterise the intrinsic wettability of the substrates, range from $20^\circ$ to $110^\circ$. Droplet volumes range from $1$ to $2~\mu\mathrm{L}$, corresponding to footprint diameters of $0.5$--$3~\mathrm{mm}$. Footprint contours are measured in image pixels ($2.762~\mu$m per pixel), and we give experimental sizes in mm. Images were acquired in bright-field mode on an Olympus BX41M microscope with a $5\times$ objective (NA $=0.10$) and a Basler acA2000-165uc camera. Details of the materials, surface preparation and experimental methods are given in our earlier work~\cite{lama2025iso}.
\subsection{Synthetic droplet footprint data}
\label{sec:synthetic}
At present, no general theory predicts the footprint of a sessile droplet on a real substrate \cite{huh1977effects, swain1998contact, wolansky1998actual, wu2025unveiling}. Intrinsic substrate texture, heterogeneity and defects, as well as solutes and particulates within the liquid, alter contact-line pinning, changing footprint morphology. Droplet shape, nominally of the same liquid on the same substrate, can differ from one experiment to the next. These variations can perturb the stationary contact line and thus the droplet footprint. Although direct numerical simulations based on minimising interfacial energies can predict droplet shapes for a prescribed surface pattern, each simulation is restricted to the footprints permitted by the assumed substrate model and incurs a substantial computational cost per shape~\cite{wu2025unveiling}. Experimental footprints, on the other hand, are few and carry no ground truth: the number of independent shape variables and their numerical estimate are not known in advance. To assess whether unsupervised learning can recover the underlying shape descriptors of droplet footprints, we require a dataset in which these descriptors are known by construction. We therefore generate synthetic datasets of closed contours that depart from circularity in controlled ways, spanning the shape classes observed on real substrates. For example, an elongation-dominated shape is observed on uniaxially anisotropic substrates, polygonal footprints are observed on lattices of micropillars, and multimode footprints emerge in the presence of independent sources of heterogeneity~\cite{lou2022polygonal, wu2025unveiling}. Our synthetic dataset comprises 12\,000 droplet footprints, divided equally among five classes. Each footprint is represented by a closed contour $\Gamma$, centred at $\mathbf{x}_c=(x_c,y_c)$, effectively the `position' of the droplet, defined as $\Gamma=\{\mathbf{x}_c+r(\varphi)(\cos\varphi,\sin\varphi)^T:\varphi\in[0,2\pi)\}$,
with radial profile
\begin{equation}
r(\varphi) = a_0 + \sum_{n=1}^{N} a_n \cos\bigl(n\varphi - \psi_n\bigr),
\label{eq:synthetic_profile}
\end{equation}
where $\varphi$ is the polar angle, $a_0$ is the mean radius, and $a_n$ and $\psi_n$ are the amplitude and phase of the $n$-fold mode. The active modes set the prescribed shape, and the phases set the orientation. Coefficients are chosen so that $r(\varphi) > 0$, which keeps the contour star-shaped. Each contour is sampled at $M = 256$ angles, $\varphi_k = 2\pi k/M$ with $k = 0, 1, \ldots, M-1$, and rendered on a $256 \times 256$ pixel grid. The five classes are shown in Fig.~\ref{fig1}(a). The \emph{circle} class, with $a_n = 0$ for all $n \geq 1$, is the isotropic baseline. In the \emph{ellipse}, \emph{triangle} and \emph{square} classes, a single mode, $n = 2$, $3$ or $4$, is active. To make the dataset more diverse, we add a \emph{multimode} class, in which modes $n = 2$--$5$ are active together. The size $a_0$ is drawn uniformly from $12$--$44$~pixels, and the relative amplitudes $a_n/a_0$ are drawn uniformly from class-specific ranges: $0.15$--$0.35$ (ellipse), $0.12$--$0.28$ (triangle), $0.10$--$0.22$ (square) and $0.05$--$0.18$ for each mode of the multimode class. Each class (formed by 2400 footprints) comprises thus a considerable range of sizes and deformation. The centroid position $\mathbf{x_c}$ is randomly sampled within the frame, while each phase $\psi_n$ is independently drawn from a uniform distribution over $[0,2\pi)$. The synthetic footprints have no physical size. We give them one by setting one synthetic pixel equal to $37~\mu$m, so that their radii, $12$--$44$ pixels, span $0.44$--$1.63$~mm. This range contains the measured radii of the experimental droplets of Sec.~\ref{sec:res_wetting}, $0.75$--$1.48$~mm. All sizes in this article, synthetic and experimental, are given in mm. Any scale from $34$ to $62~\mu$m per pixel keeps all these droplets inside the training range (Sec.~\ref{sec:res_physical}).
\section{Methods: Morphology Manifold and Latent Space Learning}
\subsection{Morphology manifold of droplet footprints}
We describe footprint $i$ of a set $\{f_i\}_{i=1}^{P}$ by its geometric state
\begin{equation}
f_i=(\mathbf{x}_{ci},s_i,\Psi_i,\mathcal{C}_i),
\label{eq:footprint_state}
\end{equation}
where $\mathbf{x}_{ci}=(x_{ci},y_{ci})$ is the centroid, $s_i$ a characteristic size, $\Psi_i\in[-\pi,\pi)$ the orientation in the laboratory frame, and $\mathcal{C}_i$ the morphological class (circle, ellipse, triangle, square or multimode). Position and orientation are extrinsic, whereas size and class are intrinsic to the morphology. A raw image $\mathbf{I}$, flattened to $D=256\times256$ pixel values, is a point in a high-dimensional pixel space. There, the extrinsic variables dominate the Euclidean distance between images and mix different shapes. Removing them isolates the intrinsic coordinates $(s_i,\mathcal{C}_i)$ and separates the classes onto the \emph{morphology manifold} [Fig.~\ref{fig2}(b),(c)]. We map each image onto this manifold in three steps,
\[
\underset{\text{input image}}{\mathbf{I}}
\;\longrightarrow\;
\Gamma
\;\longrightarrow\;
\mathcal{D}
\;\longrightarrow\;
\underset{\text{latent vector}}{\mathbf{z}},
\]
where $\Gamma$ is the segmented boundary, $\mathcal{D}$ a geometric descriptor and $\mathbf{z}\in\mathbb{R}^{d}$ the latent vector. Segmentation discards photometric variations such as illumination and contrast. The Fourier step removes $\mathbf{x}_{ci}$ and $\Psi_i$ [Fig.~\ref{fig1}(c)]. The learning step compresses $\mathcal{D}$ into $\mathbf{z}$, which encodes only $(s_i,\mathcal{C}_i)$ [Fig.~\ref{fig1}(d)].
\subsection{Geometric descriptor from Fourier modes}
\label{sec:fourier}
The contact line is extracted as $M$ points $\mathbf{X}_k=(x_k,y_k)^T$. Relative to the area centroid $\mathbf{x}_c$, each point has the distance $r_k=|\mathbf{X}_k-\mathbf{x}_c|$ and the angle $\varphi_k=\operatorname{atan2}(y_k-y_c,\,x_k-x_c)$. For a contour that is star-shaped about $\mathbf{x}_c$, this gives a single-valued profile $r(\varphi)$, $\varphi\in[-\pi,\pi)$, which we expand as
\begin{equation}
r(\varphi) = \sum_{n=-N}^{N} c_n\, e^{\mathrm{i} n\varphi}
= a_0 + \sum_{n=1}^{N} a_n \cos(n\varphi - \psi_n),
\label{eq:fourier_series}
\end{equation}
with $c_n=|c_n|\,e^{-\mathrm{i}\psi_n}$ and $c_{-n}=c_n^{*}$. The mean radius is $a_0=c_0$, and $a_n=2|c_n|$ for $n\geq1$. This is the form used to generate the synthetic sets [Eq.~\eqref{eq:synthetic_profile}]. The coefficients are
\begin{equation}
c_n = \frac{1}{2\pi}\int_{-\pi}^{\pi} r(\varphi)\, e^{-\mathrm{i} n\varphi}\, d\varphi ,
\label{eq:fourier_coeff}
\end{equation}
which we evaluate as a discrete Fourier transform, after sorting the points by angle and interpolating $r$ linearly, with periodic boundaries, onto $N_\varphi=720$ uniformly spaced angles. Each footprint is then described by $f_i=(x_{ci},y_{ci},a_{0i},\ldots,a_{Ni},\psi_{1i},\ldots,\psi_{Ni})^T\in\mathbb{R}^{2N+3}$, where $a_0$ is the size, and $a_n$ and $\psi_n$ are the amplitude and phase of the $n$-fold deformation. In the notation of Eq.~\eqref{eq:footprint_state}, $f_i$ still contains the extrinsic variables $(\mathbf{x}_{ci},\Psi_i)$.\par
\emph{Removing position and orientation.} Measuring the contour from its centroid removes the position. A rotation by $\Psi$ leaves the amplitudes unchanged but shifts all phases, $\psi_n\to\psi_n+n\Psi$, so discarding the phases removes the orientation. The relative phases $\tilde{\psi}_{n,i}=\psi_{n,i}-n\hat{\Psi}_i$, obtained by rotating each footprint until the phase of its dominant mode vanishes, are also invariant and describe how the modes are arranged. The descriptor of footprint $i$ is
\begin{equation}
\mathcal{D}_i = \bigl(a_{0,i},\, a_{1,i}/a_{0,i},\, \ldots,\, a_{N,i}/a_{0,i}\bigr)^T \in \mathbb{R}^{N+1}.
\end{equation}
It contains only the size and the shape relative to the mean radius, and it is the same for two footprints that differ by a translation or a rotation.  
Each footprint is thus reduced from $D$ pixel values to the $2N+3$ variables of $f_i$ and to the $N+1$ components of $\mathcal{D}_i$.\par
\emph{Choice of $N$.} We choose $N$ from the fraction of the Fourier power in the discarded modes,
\begin{equation}
E(N) =
\frac{\int_{-\pi}^{\pi} [r(\varphi)-r_N(\varphi)]^2\,d\varphi}
{\int_{-\pi}^{\pi} r^2(\varphi)\,d\varphi}
=
\frac{\sum_{n=N+1}^{\infty}a_n^2}
{2a_0^2+\sum_{n=1}^{\infty}a_n^2},
\label{eq:truncation_error}
\end{equation}
where $r_N(\varphi)$ is Eq.~\eqref{eq:fourier_series} truncated at $N$. The second equality follows from Parseval's theorem. For small deformations, $r\approx a_0$, and $\sqrt{E(N)}$ is the r.m.s.\ truncation error relative to the mean radius. The normalisation by the total power, including $a_0$, matters for nearly circular footprints, whose higher amplitudes come mainly from pixel discretisation.
\subsection{Learning the morphology manifold}
\label{sec:learning}
The descriptor has $N+1=33$ components, but the footprint geometry has far fewer degrees of freedom. Size and elongation describe circles and ellipses, whereas more complex footprints need shape parameters whose number and nature are not known in advance. We therefore seek latent coordinates $\mathbf{z}_i\in\mathbb{R}^{d}$, with $d\ll N+1$, from which the descriptor can be reconstructed,
\begin{equation}
\mathcal{D}_i \;\longmapsto\; \mathbf{z}_i \in \mathbb{R}^{d} \;\longmapsto\; \hat{\mathcal{D}}_i,
\label{eq:encode_decode}
\end{equation}
and we estimate the number of intrinsic parameters as the smallest $d$ that reconstructs the footprints accurately. Because these parameters are unknown, they cannot be given as labels, so we use unsupervised methods. The class labels then play no role in the latent space, and unlabelled experimental footprints are embedded in the same way as synthetic ones. Principal component analysis (PCA) approximates the morphology manifold by the best-fitting linear subspace, whereas a variational autoencoder (VAE) learns a smooth nonlinear map that can follow a curved manifold.\par
\paragraph{Principal component analysis (PCA).}
With the mean descriptor $\bar{\mathcal{D}}=K^{-1}\sum_{i=1}^{K}\mathcal{D}_i$ and the $d$ leading right singular vectors $\mathbf{U}=[\mathbf{u}_1,\ldots,\mathbf{u}_d]$ of the centred data matrix~\cite{pearson1901lines}, the latent coordinates are the scores $\mathbf{z}_i=\mathbf{U}^T(\mathcal{D}_i-\bar{\mathcal{D}})$, and the reconstruction is $\hat{\mathcal{D}}_i=\bar{\mathcal{D}}+\sum_{q=1}^{d}z_{i,q}\,\mathbf{u}_q$. Each footprint is thus the mean descriptor plus a superposition of $d$ principal deformation patterns.
\paragraph{Variational autoencoder (VAE).}
A VAE~\cite{kingma2014auto} replaces the linear projection by a nonlinear encoder $\mathcal{E}$ and decoder $\mathcal{G}$, fully connected networks. Each layer maps its input vector $\mathbf{h} \mapsto \chi(\mathbf{W}\mathbf{h}+\mathbf{b})$, where $\mathbf{W}$ is a weight matrix, $\mathbf{b}$ a bias vector and $\chi=\tanh$ the activation function. The encoder has two hidden layers of 128 units, $(N+1)\to128\to128\to2d$, and the decoder mirrors it, $d\to128\to128\to(N+1)$, with a linear output layer (training details in Sec.~S1~\cite{SM}). The encoder maps each descriptor to a Gaussian distribution of latent codes, $q(\tilde{\mathbf{z}}_i|\mathcal{D}_i)=\mathcal{N}(\boldsymbol{\mu}_i,\operatorname{diag}\boldsymbol{\sigma}_i^2)$. During training, a code $\tilde{\mathbf{z}}_i=\boldsymbol{\mu}_i+\boldsymbol{\sigma}_i\odot\boldsymbol{\xi}$, with $\boldsymbol{\xi}\sim\mathcal{N}(\mathbf{0},\mathbb{I})$, is decoded to $\hat{\mathcal{D}}_i=\mathcal{G}(\tilde{\mathbf{z}}_i)$, and the loss is
\begin{align}
\mathcal{L} &= \mathcal{L}_{\rm rec} + \beta\, D_{\rm KL},
\label{eq:vae_loss}\\
D_{\rm KL} &= \frac{1}{2K}\sum_{i=1}^{K}\sum_{q=1}^{d}\bigl(\mu_{i,q}^2 + \sigma_{i,q}^2 - \log\sigma_{i,q}^2 - 1\bigr),
\label{eq:kl}
\end{align}
where $\mathcal{L}_{\rm rec}$ is the reconstruction error of Sec.~\ref{sec:loss} and $D_{\rm KL}$ is the Kullback--Leibler divergence from the prior $\mathcal{N}(\mathbf{0},\mathbb{I})$. We use $\beta=0.01$ with a free-bits constraint~\cite{kingma2016improved}, which removes the KL penalty from any latent variable that carries less than $0.5$ nats and so prevents collapse onto the prior. After training, each footprint is represented by its encoder mean, $\boldsymbol{\mu}_i=(\mu_{i,1},\ldots,\mu_{i,d})$, the VAE counterpart of the PCA scores $\mathbf{z}_i=(z_{i,1},\ldots,z_{i,d})$. At $d=2$, we write $(z_1,z_2)$ for PCA and $(\mu_1,\mu_2)$ for the VAE. All reconstructions decode this mean, $\hat{\mathcal{D}}_i=\mathcal{G}(\boldsymbol{\mu}_i)$.
\subsection{Training loss and evaluation metrics}
\label{sec:loss}
PCA and the VAE are fitted on $K=9600$ synthetic training footprints ($80\%$ of $P=12\,000$). The other $N_{\rm test}=2400$ footprints are never used in fitting and serve only for evaluation.\par
\emph{Reconstruction error.} For footprint $i$, we use the mode-weighted error
\begin{equation}
\mathcal{L}_{\rm rec}^{(i)} = \sum_{n=0}^{N}w_n\bigl(\mathcal{D}_{i,n}-\hat{\mathcal{D}}_{i,n}\bigr)^2,
\label{eq:Lrec_weighted}
\end{equation}
with weights $w_0=1$ and $w_n=1/n$ for $n\geq1$, which emphasises the large-scale shape. It enters in two ways.\par
\emph{Training loss.} PCA minimises the mean of Eq.~\eqref{eq:Lrec_weighted} over the training set among linear maps of dimension $d$. The singular value decomposition of the mode-weighted descriptors gives this minimum exactly. The VAE minimises Eq.~\eqref{eq:vae_loss} by gradient descent, with $\mathcal{L}_{\rm rec}$ averaged over a mini-batch of sampled reconstructions.\par
\emph{Test error.} The quantity we report is the mean over the test set,
\begin{equation}
\langle\mathcal{L}_{\rm rec}\rangle=\frac{1}{N_{\rm test}}\sum_{i\in{\rm test}}\mathcal{L}_{\rm rec}^{(i)},
\label{eq:test_error}
\end{equation}
with each footprint reconstructed deterministically, from its PCA scores or its VAE encoder mean, without sampling and without the KL term. All reconstruction errors in this article are test errors.\par
\emph{Contour error.} To compare reconstructions in real space, we insert the decoded amplitudes, with the original phases $\psi_n$, into Eq.~\eqref{eq:fourier_series}, without the mode $n=1$, which vanishes to first order about the area centroid,
\begin{equation}
\hat r(\varphi)=\hat a_0+\sum_{n=2}^{N}\hat a_n\cos\bigl(n\varphi-\psi_n\bigr),
\label{eq:decoded_contour}
\end{equation}
and measure the relative root-mean-square (r.m.s.) radius error,
\begin{equation}
E_{\rm rec}=\frac{1}{a_0}\Bigl\langle\bigl[\hat r(\varphi)-r(\varphi)\bigr]^2\Bigr\rangle_{\varphi}^{1/2},
\label{eq:contour_error}
\end{equation}
where $\langle\cdot\rangle_\varphi$ is the mean over the polar angle. For example, $E_{\rm rec}=0.05$ means that the contour departs from the true one by $5\%$ of the mean radius. Unlike $\mathcal{L}_{\rm rec}$, $E_{\rm rec}$ weights all modes equally.\par
\emph{Latent-space metrics.} Let $\mathcal{N}_5(i)$ be the five training footprints nearest to test footprint $i$ in the latent space ($\mathbf{z}_i$ for PCA, $\boldsymbol{\mu}_i$ for the VAE). The class separation is the five-nearest-neighbour accuracy, $A_{5\text{-NN}}=N_{\rm test}^{-1}\sum_{i\in{\rm test}}\delta_{\hat{y}_i,y_i}$, where $\hat{y}_i$ is the majority class of $\mathcal{N}_5(i)$ and $y_i$ the true class ($A_{5\text{-NN}}=1$ for perfect separation and $0.2$ at chance). The size encoding is the fraction of variance unexplained, $1-R^2=\sum_{i}(a_{0,i}-\hat a_{0,i})^2/\sum_{i}(a_{0,i}-\bar a_0)^2$, where $\hat a_{0,i}$ is the mean size of $\mathcal{N}_5(i)$, $\bar a_0$ the mean test size, and the sums run over the test set.\par
VAE training is stochastic. Each VAE is therefore trained with five random seeds on the same split, and we report the mean and standard deviation over the five runs. PCA is deterministic.\par
\section{Results and Discussion}
\subsection{Invariant Fourier descriptor}
\label{sec:res_invariance}
\begin{figure}[tbp]
    \centering
    \includegraphics[width=\columnwidth]{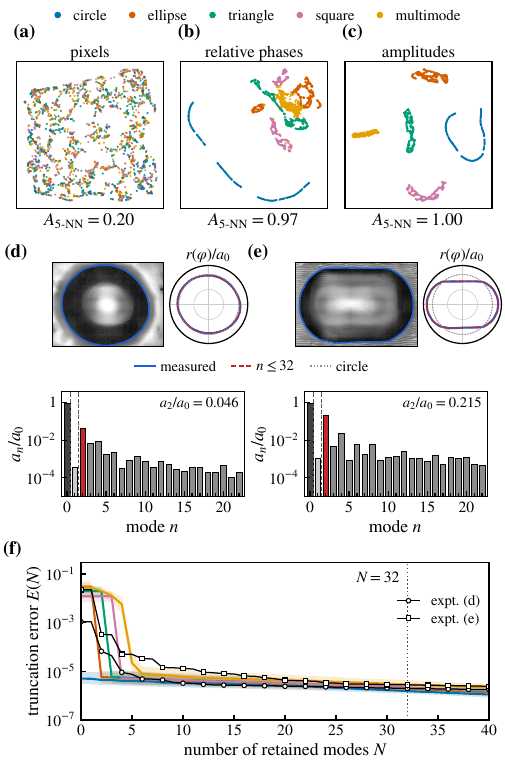}
    \caption{Invariant Fourier descriptor. (a)--(c)~UMAP of 2000 synthetic footprints described by pixels, Fourier modes with relative phases, and $\mathcal{D}$. $A_{5\text{-NN}}$ by fivefold cross-validation. (d),(e)~Footprints on smooth and wrinkled substrates: measured contour (blue), reconstruction with $n\leq32$ (red, dashed) and spectra $a_n/a_0$ ($n=2$ in red).  The light grey bar at $n=1$ (between dashed lines) marks the translation mode, which is negligible because $r(\varphi)$ is measured about the area centroid. (f)~Truncation error $E(N)$ [Eq.~\eqref{eq:truncation_error}]: synthetic medians with 16--84\% bands, and (d),(e) (symbols); dotted line, $N=32$.}
    \label{fig2}
\end{figure}

Unsupervised machine learning models are not invariant to translation and rotation. Two identical footprints at different orientations are treated as different shapes. We remove these redundancies before learning and test the effect with UMAP embeddings~\cite{mcinnes2018umap} of three descriptions [Fig.~\ref{fig2}(a)--(c)]: the raw images, the Fourier modes with position and orientation removed (phases kept relative to the dominant mode), and the size and mode amplitudes alone, $\mathcal{D}_i=(a_0,a_n/a_0)$.

For the raw images, footprints of one class scatter over the whole embedding [Fig.~\ref{fig2}(a)], and the five-nearest-neighbour (5-NN) accuracy~\cite{cover1967nearest}, $0.20$, is at chance level. This value is a lower bound, because the footprints lie at random positions in the frame. Centring and aligning the images, as the Fourier step does, removes most of the difference. Removing position and orientation separates the classes [Fig.~\ref{fig2}(b), 5-NN accuracy $0.97$], except for part of the multimode class, whose four modes have random relative phases. With the amplitudes alone, the footprints fall onto five compact branches, one per class [Fig.~\ref{fig2}(c), accuracy $1.00$]. Size and amplitudes therefore carry the class structure. The relative phases only distinguish the lobe arrangements of multimode shapes. We use $\mathcal{D}_i$ as the input to both methods.\par
Experimental footprints on a smooth and on a uniaxially wrinkled substrate are either nearly circular or elongated~\cite{lama2025iso} [Fig.~\ref{fig2}(d),(e)]. The spectrum of the nearly circular footprint is dominated by $a_0$, with $a_2/a_0\approx0.05$ and all higher modes below $0.01$. The elongated footprint has $a_2/a_0\approx0.21$, a weak $a_4/a_0\approx0.02$, and all other modes below $0.01$. Both spectra are independent of the orientation of the droplet in the image. The truncation error $E(N)$ [Fig.~\ref{fig2}(f)] starts from the normalised mean-square deviation from a circle of radius $a_0$, drops at the active modes, and saturates at a floor set by the pixel discretisation. For the experimental footprints and for all five synthetic classes, $E(N)$ plateaus below $10^{-5}$ by $N=32$. Thirty-two modes therefore capture the footprint geometry. \par 
The experimental footprints on both smooth and uniaxial wrinkled substrates are therefore described mainly by $a_0$ and $a_2/a_0$, like the single-mode class $n=2$. The size $a_0$ and the elongation $a_2$ give the long and short axes, $2(a_0+a_2)$ and $2(a_0-a_2)$, and their ratio gives $D_T\approx a_2/a_0=(\alpha_R-1)/(\alpha_R+1)$, where $D_T$ is the deformation parameter~\cite{taylor1934formation} while $\alpha_R$ is the length-to-width aspect ratio~\cite{lama2025iso}. For the two droplets (circular and elongated) shown in Fig.~\ref{fig2}(d),(e), this relation gives $D_T\approx0.05$ and $0.21$, i.e.\ $\alpha_R\approx1.10$ and $1.53$, close to the directly measured values $1.10$ and $1.53$. Higher modes $n\geq3$ capture smaller departures, such as flattened sides or pinning at defects.
\subsection{Latent dimension and footprint reconstruction}
\label{sec:res_latent}
\begin{figure}[tbp]
    \centering
    \includegraphics[width=\columnwidth]{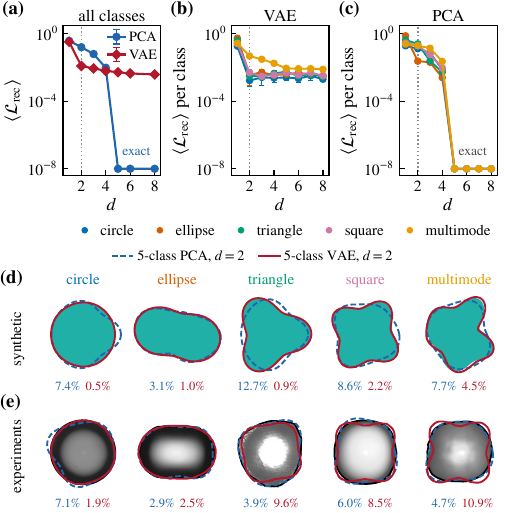}
    \caption{Latent dimension and reconstruction, five-class models. (a)~Test error $\langle\mathcal{L}_{\rm rec}\rangle$ against latent dimension $d$ (VAE, mean $\pm$ s.d., five seeds). (b),(c)~Error per class for the VAE and PCA. Exact PCA is drawn at $10^{-8}$. The $d=2$ is marked by a dotted line. (d),(e)~Reconstructions at $d=2$ by PCA (blue, dashed) and VAE (red) of median-error synthetic test footprints and of experimental footprints (black, measured). Numbers, contour error $E_{\rm rec}$ [Eq.~\eqref{eq:contour_error}].}
    \label{fig3}
\end{figure}

We first ask \textit{how} many latent variables are required to describe the sessile droplet footprints. The synthetic set gives a known answer. Each single-mode class (circle, ellipse, triangle, square) has two independent variables, $a_0$ and one amplitude $a_n$, while the multimode class has five, $a_0$ and $a_2$--$a_5$. The phases do not count (Sec.~\ref{sec:fourier}). In contrast to these known intrinsic dimensions, the Fourier descriptor $\mathcal{D}_i$ for both the synthetic and experimental footprints (on smooth and wrinkled substrates) has $N+1=33$ components. We test how well a low-dimensional latent space captures this descriptor: for each latent dimension $d$, we fit PCA and the VAE and compute the test error $\langle\mathcal{L}_{\rm rec}\rangle$ [Eq.~\eqref{eq:test_error}]. The required number of latent variables is the value of $d$ beyond which $\langle\mathcal{L}_{\rm rec}\rangle$ stops decreasing. The drop at this elbow is much larger than the spread across five independent runs ($0.0106$--$0.0149$ at $d=2$; mean $\pm$ s.d.\ in Fig.~\ref{fig3}(a),(b)), so a separate validation set would likely select the same dimension.\par
The PCA error decreases steadily and vanishes at $d=5$ [Fig.~\ref{fig3}(a)]. The VAE error drops sharply from $d=1$ to $d=2$, to $0.012$, thirteen times below PCA ($0.16$), and then decreases slowly. Per class [Fig.~\ref{fig3}(b)], the VAE error of the single-mode classes stays at $(2$--$6)\times10^{-3}$ for all $d\geq2$, whereas the multimode error falls from $0.047$ at $d=2$ to $0.009$ at $d=5$. \textit{Two} latent variables therefore suffice for each single-mode class, whereas each additional independent mode in the multimode class requires one more (five in total for $a_0$ and $a_2$--$a_5$). PCA reduces the single-mode errors only at $d=3$--$4$ [Fig.~\ref{fig3}(c)]. The two methods therefore count different quantities. PCA counts the linear dimension of the whole set, five, and the VAE counts the intrinsic dimension of each class, because a nonlinear map can place several two-variable families side by side in one plane. The latent maps at $d=2$ confirm this (Sec.~S2~\cite{SM}). PCA collapses the classes with $a_2=0$ into a narrow strip, whereas the VAE separates all five ($A_{5\text{-NN}}=1.00$, against $0.98$ for PCA). Both encode the size equally well.
The reconstructions at $d=2$ [Fig.~\ref{fig3}(d),(e)] illustrate this distinction in real space. For a representative synthetic test footprint from each class (chosen as the footprint with the median VAE contour error $E_{\rm rec}$ [Eq.~\eqref{eq:contour_error}]), the VAE reproduces each single-mode contour within $E_{\rm rec}=0.5$--$2.2\%$, whereas PCA rounds off the triangle and the square ($12.7\%$ and $8.6\%$). For the experimental footprints, the VAE is more accurate only for the round and the elongated ones ($1.9\%$ and $2.5\%$, against $7.1\%$ and $2.9\%$), whereas it replaces the triangle-, square- and multimode-like footprints with the nearest synthetic class ($8.5$--$10.9\%$, against $3.9$--$6.0\%$ for PCA), because these weakly deformed shapes lie between its training classes (Sec.~S3~\cite{SM}). Over all 68 experimental footprints, the median error at $d=2$ is $5.7\%$ for PCA and $11.7\%$ for the VAE (Table~S2~\cite{SM}). With more variables, PCA becomes exact, whereas the VAE keeps an error of $1$--$3\%$. \par 
The experimental descriptors give this count directly without a trained model. PCA of the mode-weighted amplitudes $a_n/a_0$ of the 49 footprints on flat and wrinkled substrates (circle- and ellipse-like footprints with $D_T=0$--$0.19$) finds one dominant direction, almost pure $a_2$, which carries about $98\%$ of the shape variance, for these footprints and for all 68 ($D_T=0$--$0.62$). The next mode, $a_4$, has an r.m.s.\ amplitude $a_4/a_0=0.01$, six times smaller than that of $a_2$ ($0.06$). The experimental footprints are thus described by one shape variable, the elongation, plus the size $a_0$. This sets $d=2$ for the model used on the experimental footprints (Sec.~\ref{sec:res_physical}).
\begin{figure}[tbp]
    \centering
    \includegraphics[width=\linewidth]{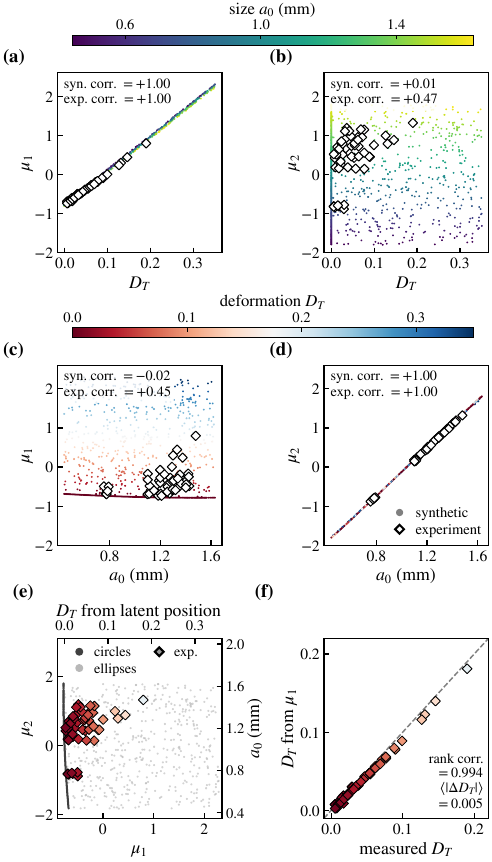}
     \caption{Latent variables of the circle--ellipse VAE: 960 held-out synthetic footprints (points) and 49 experimental footprints (diamonds, encoded only). (a)--(d)~$\mu_1$, $\mu_2$ against $D_T$ and $a_0$, with Pearson correlations. (e)~Latent plane; top and right axes from linear fits. (f)~$D_T$ from $\mu_1$ against measured $D_T$; rank (Spearman) correlation and mean absolute error.}
\label{fig4}
\end{figure}
\subsection{Physical meaning of the two latent variables}
\label{sec:res_physical}
The footprints on uniaxial wrinkles need only two variables, size and elongation (Sec.~\ref{sec:res_latent}). We describe them with a VAE for two reasons. Its prior, a standard Gaussian, fixes the origin and the scale of the latent plane, and its decoder maps any point of that plane back to a footprint, which we use to build the morphology diagram (Sec.~\ref{sec:res_wetting}). We also check with the deterministic autoencoder; it gives nearly the same results (Sec.~S4~\cite{SM}). The footprints are weakly deformed, close to circles and ellipses ($D_T\leq0.19$ for the 49 footprints), so the model needs $d=2$ and training shapes of this kind. The five-class VAE does not suit them: its ellipses start at $D_T=0.15$, and it places nearly circular footprints among the square and multimode ones (Sec.~S3~\cite{SM}). We therefore train a two-dimensional circle--ellipse VAE on the descriptors $\mathcal{D}_i$ of 2400 synthetic circles and 2400 synthetic ellipses, with $D_T$ uniform in $0$--$0.35$. The ellipses follow the single-mode profile of Eq.~\eqref{eq:synthetic_profile}, which is close to a true ellipse for $D_T\lesssim0.20$, the range of the experiments. Because these footprints contain only $a_0$ and $a_2$, the model reads in effect $(a_0,D_T)$. The small higher modes of the experimental footprints change the encoded $D_T$ by at most $0.008$.\par
\begin{figure*}[htb]
    \centering
    \includegraphics[width=\textwidth]{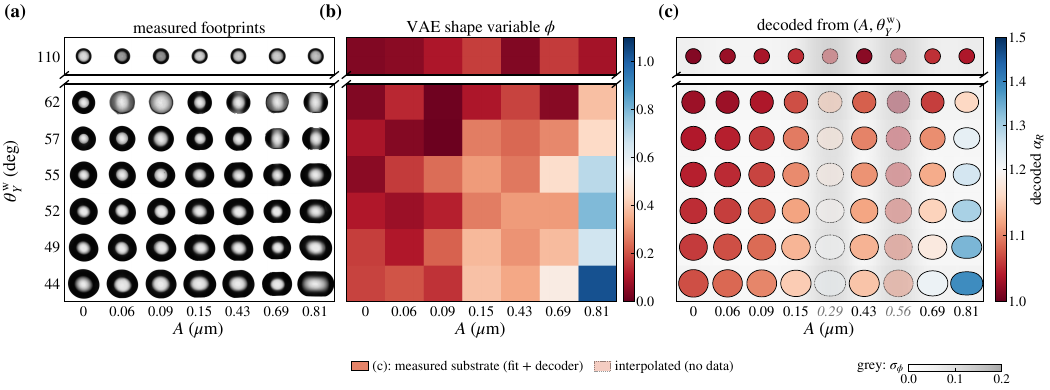}
    \caption{Morphology diagram on the $(A,\theta_Y^{\rm w})$ plane (note the broken axis). (a)~Measured footprints, at one scale (tile width $3.6$~mm). (b)~VAE shape variable $\phi$. (c)~Footprints decoded from Gaussian-process fits of $(\mu_1,\mu_2)$; colour, decoded $\alpha_R$ (white, $1.2$). Faded symbols, interpolation at $A=0.29$ and $0.56~\mu$m; grey background, fit uncertainty $\sigma_\phi$.}
    \label{fig5}
\end{figure*}
The two latent variables are the elongation and the size. We rotate the latent plane so that $\mu_2$ follows the size: a least-squares fit of $a_0$ on the encoder means gives the size direction, and $\mu_1$ is the direction perpendicular to it, chosen without $D_T$. We keep the names $(\mu_1,\mu_2)$ for the rotated encoder means (Sec.~\ref{sec:learning}). The rotation and the linear fits below use the 3840 training footprints, and we test them on the 960 held-out footprints [Fig.~\ref{fig4}]. $\mu_1$ is linear in $D_T$ and $\mu_2$ in $a_0$ [Fig.~\ref{fig4}(a),(d)], and the cross-correlations vanish [Fig.~\ref{fig4}(b),(c), $|\mathrm{corr.}|\leq0.02$]. Linear fits on the training footprints give
\begin{equation}
\mu_1 = 8.59\,(D_T-0.088),\qquad \mu_2= 3.04\,(a_0-1.04\,\mathrm{mm}),
\label{eq:latent_laws}
\end{equation}
{with $R^2=0.999$ for $\mu_1$ and $0.9999$ for $\mu_2$ on the held-out footprints.}\par
$D_T$ and $a_0$ are effectively the two directions along which circles and ellipses vary. Training separates them into two independent axes and provides the decoder. With eight latent variables, the VAE still uses only two. The other six carry less information than the free-bits threshold (Sec.~S5 and Fig.~S5~\cite{SM}). The experimental footprints follow the same linear relations. We encode the experimental footprints without retraining, with their measured radii in mm, $a_0=0.75$--$1.48$~mm, inside the training range $0.44$--$1.63$~mm (Sec.~\ref{sec:synthetic}). The choice of the synthetic scale does not affect the results. Any scale from $34$ to $62~\mu$m per synthetic pixel keeps all these experimental droplets inside the training range. Over this interval, the radius read back from $\mu_2$ with Eq.~\eqref{eq:latent_laws} deviates from the measured one by $0.6$--$1.7\%$ ($0.7\%$ and $R^2=0.998$ at $37~\mu$m per pixel). $\mu_1$ is linear in the measured $D_T$ (corr.\ $0.998$) and $\mu_2$ in $a_0$ (corr.\ $1.00$). The cross-correlations, $|\mathrm{corr.}|\approx0.45$, come from the data: on wrinkles, only the large-amplitude, low-contact-angle droplets elongate. Inverting Eq.~\eqref{eq:latent_laws} recovers $D_T$ from the encoded position for all experimental footprints [Fig.~\ref{fig4}(f), rank corr.\ $0.994$, mean absolute error $0.005$]. Adding another 226 experimental footprints to the training set changes none of these results beyond the spread between seeds (Sec.~S6~\cite{SM}). 
\subsection{Morphology diagram of droplets on wrinkles}
\label{sec:res_wetting}
The 49 experimental footprints of Secs.~\ref{sec:res_latent} and \ref{sec:res_physical} come from our previous study~\cite{lama2025iso}. Each is a $2~\mu$L water droplet on a uniaxially wrinkled substrate (PDMS surface), with wrinkle amplitude $A=0$--$0.81~\mu$m and intrinsic contact angle $\theta_Y^\mathrm{w}=44^\circ$--$110^\circ$. On the $(A,\theta_Y^\mathrm{w})$ plane, the footprints show two trends [Fig.~\ref{fig5}(a)]. The footprint increases in size as $\theta_Y^\mathrm{w}$ decreases, at every $A$. It elongates only when $A$ is large and $\theta_Y^\mathrm{w}$ is low. Reference~\cite{lama2025iso} separated round from elongated footprints by a chosen aspect-ratio threshold, $\alpha_R=1.2$. Here we ask whether the two latent variables ($\mu_1, \mu_2$) recover these trends, although neither $A$ nor $\theta_Y^\mathrm{w}$ enters the training.\par
The size coordinate $\mu_2$ recovers the first trend: across the 49 droplets, it correlates with the intrinsic contact angle (Spearman rank correlation $\rho(\mu_2, \theta_Y^\mathrm{w}) = -0.93$) and shows no monotonic dependence on wrinkle amplitude ($\rho(\mu_2, A) = -0.05$). This is the geometry of wetting: at fixed volume, a spherical cap at $\theta_Y^\mathrm{w}=44^\circ$ has a footprint $1.78$ times wider than one at $110^\circ$, close to the measured ratio of mean radii, $1.81$. The shape coordinate $\mu_1$ recovers the second trend. We read it on a fixed scale, $\phi=(\mu_1-\mu_1^{\mathrm{c}})/(\mu_1^{\mathrm{e}}-\mu_1^{\mathrm{c}})$, where $\mu_1^{\mathrm{c}}$ and $\mu_1^{\mathrm{e}}$ are the mean values of $\mu_1$ for the synthetic circles and ellipses [Fig.~S6(c)~\cite{SM}]. Thus $\phi=0$ for a circle and $\phi=1$ for the mean synthetic ellipse ($D_T=0.176$), and, since $\mu_1$ is linear in $D_T$ [Eq.~\eqref{eq:latent_laws}], $\phi\approx D_T/0.176$. The map of $\phi$ has the structure of the measured footprints [Fig.~\ref{fig5}(a),(b)]. Footprints are round ($\phi<0.2$, i.e. $\alpha_R < 1.2$) at $\theta_Y^\mathrm{w}\geq62^\circ$ for every $A$, and at small $A$ for every $\theta_Y^\mathrm{w}$. They elongate only when a large amplitude and a low contact angle act together, up to $\phi=1.03$ ($\alpha_R=1.47$) at $(A,\theta_Y^\mathrm{w})=(0.81~\mu\mathrm{m},44^\circ)$. Accordingly, $\phi$ increases with $A$ ($\rho = 0.66$) and decreases with $\theta_Y^\mathrm{w}$ ($\rho = -0.54$). It orders the 49 footprints as $\alpha_R$ does ($\rho = 0.99$), as expected, because $D_T$ enters the descriptor. The latent variables thus describe the footprint alone, and their dependence on $A$ and $\theta_Y^\mathrm{w}$ comes from wetting on wrinkles, not from the model.\par
Footprints decoded along $\mu_1$ elongate smoothly, and the encoded experimental footprints fall on the decoded curve of $\alpha_R$ [Fig.~S6(a),(b)~\cite{SM}]. The shape coordinate is resolved to $\delta\phi\approx0.05$ [Fig.~S6(d)~\cite{SM}]. We perturbed each image 25 times, by zoom ($\pm10\%$), blur, pixel noise and segmentation threshold ($\pm15\%$), and drew four encoder samples per copy. The perturbations move $\phi$ by $0.008$ (median s.d.), less than the encoder spread, $0.05$. At this resolution, the round and the elongated footprints of Fig.~\ref{fig5}(b) remain separated. Thus, the separation between round and elongated footprints is robust to both imaging perturbations and encoder uncertainty.\par
Finally, we map how the substrate sets the two variables. No theory gives $\mu_2(A,\theta_Y^\mathrm{w})$ and $\mu_1(A,\theta_Y^\mathrm{w})$ on wrinkled substrates. We measure them at the 49 substrates and fit a smooth surface through each by Gaussian-process regression (Sec.~S8~\cite{SM}), as an order parameter measured at a set of control parameters gives a phase diagram. The decoder turns the fitted $(\mu_1,\mu_2)$ at any $(A,\theta_Y^\mathrm{w})$ into a footprint [Fig.~\ref{fig5}(c)], and the decoded map shows both trends. In a leave-one-out test, the surfaces fitted to 48 droplets give the footprint of the 49th with a mean aspect-ratio error of $0.029$ (rank corr.\ $0.84$) and a size error of $2.9\%$ (Fig.~S7~\cite{SM}). The fit, not the VAE, sets this accuracy: the same regression applied to the measured $\alpha_R$ and $a_0$ gives the same errors, because $(\mu_1,\mu_2)$ are linear in $(D_T,a_0)$ [Eq.~\eqref{eq:latent_laws}]. The latent plane contributes the two coordinates and a decoder that returns the full contour. The map is reliable only near the measured substrates. It smooths the corner $(0.81~\mu\mathrm{m},44^\circ)$, where the decoded $\alpha_R=1.39$ is below the measured $1.47$, and its uncertainty is large in the gaps of the grid, $A=0.15$--$0.43~\mu$m and $\theta_Y^\mathrm{w}=62^\circ$--$110^\circ$ [grey in Fig.~\ref{fig5}(c)]. Within the measured range, the two latent variables thus turn the morphology map of Ref.~\cite{lama2025iso} into a continuous description of the footprint on the $(A,\theta_Y^\mathrm{w})$ plane. However, this validation is limited to a given liquid–surface-tension regime and uniaxially wrinkled surfaces of fixed periodicity. Extending this study to varying periodicities and fluid properties remains a natural next step.
\begin{figure}[tbp]
    \centering
    \includegraphics[width=\linewidth]{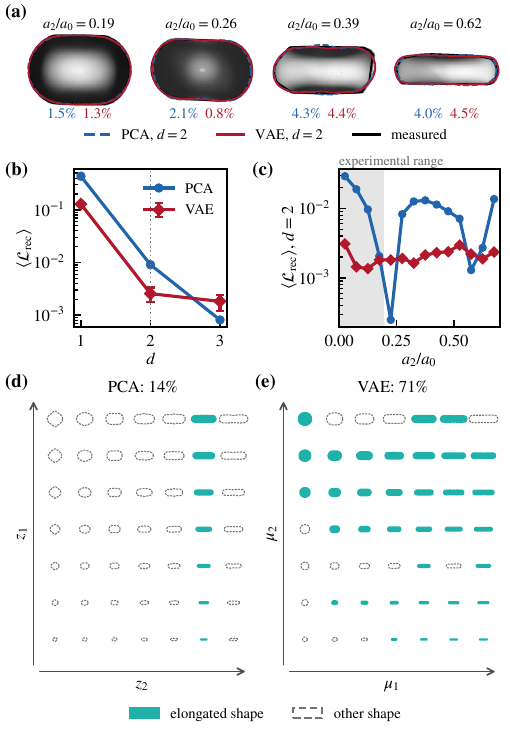}
    \caption{PCA and VAE for a wide range of elongation, trained on 8000 synthetic capsules (aspect ratio 1--4). (a) Experimental footprints: measured (black), PCA (blue, dashed) and VAE (red) contours at $d=2$, with $a_2/a_0$ (top) and $E_{\rm rec}$ (bottom). (b) Test error versus $d$ (VAE: mean $\pm$ s.d., three seeds). (c) Median test error at $d=2$ versus $a_2/a_0$; grey band, range of the 49 droplets. (d) PCA and (e) VAE footprints decoded on a $7\times7$ latent grid and drawn at equal size. Horizontal axis: shape (elongation) and the vertical axis: size. Filled: close to the training shapes; dashed: other. Percentages give the filled fraction.}
    \label{fig6}
\end{figure}
\subsection{Elongated footprints and decoder reconstruction}
\label{sec:res_elongation}
We now test the two methods beyond small deformations, on experimental footprints, on strongly elongated footprints and on the decoder. Within one family of small deformations, PCA is enough. Trained on the same circles and ellipses (Sec.~\ref{sec:res_physical}), PCA reconstructs the 49 footprints with a median error $E_{\rm rec}=0.92\%$, and the VAE with $2.02\%$ (Table~S2~\cite{SM}). The two models return the same shape and differ only in size: PCA returns $a_0$ exactly, and the VAE decoder within about $1.6\%$. With the measured $a_0$, the VAE error falls to $0.94\%$ (Sec.~S3~\cite{SM}). For $a_2/a_0\leq0.19$, the space of shapes is therefore nearly flat, and a linear projection is enough.\par
Strongly elongated footprints leave this range. At large wrinkle amplitude and low contact angle, the contact line pins along the ridges, and the footprint has nearly straight sides and rounded ends~\cite{chung2007anisotropic,kusumaatmaja2008anisotropic,lama2025iso}. It is closer to a capsule than to an ellipse. Figure~\ref{fig6}(a) shows four such footprints, with $a_2/a_0=0.19$--$0.62$. The ellipses of the five-class set [Eq.~\eqref{eq:synthetic_profile}] contain no higher modes, and above $a_2/a_0=0.2$ they develop a waist. The five-class models therefore fail on the two most elongated footprints. At $d=2$, they reconstruct the footprints at $a_2/a_0=0.19$ and $0.26$ within $E_{\rm rec}=1.3$--$2.9\%$, but give $5.3$--$23\%$ at $0.39$ and $0.62$, and the VAE does not improve at $d=5$ (Fig.~S8 and Sec.~S9~\cite{SM}).\par
We therefore train PCA and the VAE on \old{$8000$ synthetic capsules}, two semicircles joined by straight segments, with $\alpha_R=1$--$4$ ($a_2/a_0$ up to $0.7$), $a_0=12$--$44$~pixels ($0.44$--$1.63$~mm) and random orientation (Sec.~S1~\cite{SM}). The family has two variables, size and aspect ratio, but it is curved in the space of descriptors. As a capsule lengthens, $a_4$ first falls to zero and then grows, whereas for an ellipse it grows monotonically (Sec.~S10~\cite{SM}). The VAE follows this curve, and PCA does not. At $d=2$, the VAE test error is $2.6\times10^{-3}$, against $9.1\times10^{-3}$ for PCA, which needs $d=3$ to do better [Fig.~\ref{fig6}(b)]. Along the whole family, the VAE error stays between $1.4\times10^{-3}$ and $3\times10^{-3}$. The PCA error is small only near $a_2/a_0\approx0.22$ and $0.58$, where its plane crosses the family, and near the circle it is about ten times the VAE error [Fig.~\ref{fig6}(c)].\par
The decoder shows the clearest difference [Fig.~\ref{fig6}(d),(e)]. On a regular $7\times7$ latent grid, $71\%$ of the VAE points decode to elongated shapes, against $14\%$ for PCA. The flat PCA plane leaves the curved family, and most of its points decode to pinched or polygonal contours. The VAE decoder thus generates realistic footprints from two variables, except in the corners of the plane, which contain no training data.\par
A nonlinear representation therefore helps when a few variables must describe several shape classes or a wide, curved family, and its decoder is the main reason to prefer it. PCA is better for exact reconstruction, including size. Outside the training family, the VAE loses its advantage. Within one narrow family, the two methods agree in shape.
\section{Conclusion}
The shape of a droplet footprint encodes information about liquid--substrate interactions and substrate topography. However, raw contour coordinates couple shape to translation and rotation, while conventional geometric descriptors assume a prescribed shape class. Here, we combine a Fourier representation of the contact line with unsupervised learning to identify the intrinsic shape variables and dimensionality of a footprint class without prescribing them. For droplets on uniaxial wrinkles, two variables suffice to describe the footprint: size and elongation, with a single shape mode, $a_2$, accounting for $98\%$ of the shape variance. A VAE trained solely on synthetic circles and ellipses recovers these variables as two linear coordinates, $\mu_2$ linear in $a_0$ and $\mu_1$ linear in $D_T$, and the experimental footprints follow the same trend. In this regime, the latent coordinates merely capture information already contained in the Fourier descriptor. The key contribution of the model is its decoder. By mapping substrate parameters onto the latent plane via regression and decoding back to contour space, it interpolates the morphology map between measured substrates. In leave-one-out cross-validation, this predicts omitted footprints with mean errors of $0.03$ in aspect ratio and $3\%$ in size. For a class of small deformations, PCA does as well, and it recovers the size exactly. Outside the training class, the VAE loses its advantage. The method needs star-shaped contours, and the morphology map uses one liquid, one droplet volume and 49 footprints on flat and wrinkled substrates. Footprints on patterned, chemically heterogeneous and biological surfaces, where the relevant variables are not known in advance, are the natural next test.
\section*{Declarations}

\noindent{\bf Acknowledgment} We acknowledge funding from the European Union (HORIZON-CL4-2021-RESILIENCE-01-20) underwritten by UKRI (InnovateUK 10042469) for the Triple-A-COAT consortium. JTC thanks the EPSRC (EP/V056891/1) and the Royal Academy of Engineering (RCSRF1920/10/60) for funding a Research Chair.  The authors used Claude (Anthropic) for assistance with manuscript drafting, code debugging, and organisation. All scientific claims, simulations, analyses, and interpretations are the authors' own, and all text has been reviewed and revised by the authors. 

\smallskip

\noindent{\bf Conflicts of Interest} The authors do not have conflicts of interest.

\smallskip

\noindent{\bf Author Contributions} HL and JTC designed the study. Data collection was performed by HL. Data analysis and modelling were performed by HL with contributions from JTC. The manuscript was drafted by HL with contributions from JTC. All authors read and approved the final manuscript.

\smallskip
\noindent{\bf Data Availability} The data that support the findings of this study are openly available on Zenodo at \url{https://doi.org/10.5281/zenodo.25465684} (Ref.: Lama, H., \& Cabral, J. T. (2026). \textit{Droplet Morphology on Textured Substrates using Unsupervised Representation Learning} [Dataset]. Zenodo).

\bibliography{ref}
\bibliographystyle{apsrev4-2}
\end{document}


\title{Supplemental Material for: Droplet Morphology on Textured Substrates using \\ Unsupervised Representation Learning}

\author{Hisay Lama}
\author{Jo\~ao T. Cabral}
\affiliation{Department of Chemical Engineering, Imperial College London, London SW7 2AZ, United Kingdom}
\date{\today}

\maketitle
\tableofcontents

\vspace{0.5cm}


\section{Network and training}
\label{sm:training}
The VAE encoder and decoder are implemented as fully connected neural networks with architectures $(N+1)\to128\to128\to2d$ and $d\to128\to128\to(N+1)$, respectively. Both networks use hyperbolic-tangent activation functions and uniform weight initialisation~\cite{glorot2010understanding}, with $N+1=33$. The encoder has $2d$ outputs, $\bm\mu$ and $\log\bm\sigma^2$. The network is trained with Adam~\cite{kingma2015adam} on the mode-weighted reconstruction error $\mathcal{L}_{\rm rec}$ of the main text, with weights $w_0=1$ and $w_n=1/n$ for $n\geq1$, averaged over each mini-batch of training footprints and computed from the sampled latent codes $\tilde{\mathbf{z}}=\bm\mu+\bm\sigma\odot\bm\xi$. The VAE minimises the training loss
\begin{equation}
\mathcal{L}=\mathcal{L}_{\rm rec}+\beta\sum_{q=1}^{d}\max\bigl(D_{\rm KL}^{(q)},\lambda\bigr),
\label{eq:sm_loss}
\end{equation}
where $D_{\rm KL}^{(q)}$ is the Kullback--Leibler divergence of latent variable $q$ from a standard normal distribution. $\beta$ rises linearly from $0$ to $\beta_{\max}=0.01$ over the first 30 epochs (KL warm-up)~\cite{bowman2016generating}, and the floor $\lambda=0.5$~nats (free bits)~\cite{kingma2016improved} keeps every latent variable in use. Since $\beta\ll1$, the reconstruction term dominates the loss. PCA is computed by singular value decomposition of the centred, mode-weighted training data. The settings are listed in Table~\ref{tab:sm_config}.

The synthetic footprints are split 80:20 into training and test sets, stratified by class, and all results of Fig.~3 of the main text are averaged over five random seeds of the network initialisation. The training loss, Eq.~\eqref{eq:sm_loss}, is used only to fit the network. Every reconstruction error reported in the main text and in this Supplemental Material is a test error, $\langle\mathcal{L}_{\rm rec}\rangle$: the mean of $\mathcal{L}_{\rm rec}$ over the $2400$ held-out test footprints, decoded from the encoder means $\bm\mu$ without sampling and without the KL term. The circle--ellipse VAE of Figs.~4 and~5 of the main text uses the same settings and seed~0. Experimental descriptors are scaled with the constants of its training set, \old{with $a_0$ in mm, the unit of the synthetic training footprints ($37~\mu$m per synthetic pixel, Sec.~II~B of the main text)}.

\begin{table}[h]
\caption{Network and training settings of the VAE (the AE omits the KL term).}
\label{tab:sm_config}
\begin{ruledtabular}
\begin{tabular}{ll}
Input & descriptor $\mathcal{D}$, $N+1=33$ components \\
Encoder & $33\to128\to128\to2d$ ($\bm\mu$, $\log\bm\sigma^2$) \\
Decoder & $d\to128\to128\to33$ \\
Activation, initialisation & $\tanh$, Xavier uniform \\
Optimiser & Adam, learning rate $3\times10^{-3}$, mini-batch 256, 120 epochs \\
Loss & Eq.~\eqref{eq:sm_loss} \\
KL weight & $\beta_{\max}=0.01$, linear warm-up over 30 epochs \\
Free bits & $\lambda=0.5$ nats per latent variable \\
Data split, seeds & 80:20 stratified by class; 5 seeds \\
\end{tabular}
\end{ruledtabular}
\end{table}

\begin{figure*}[h]
\centering
\IfFileExists{Figure_S1.pdf}{\includegraphics[width=\textwidth]{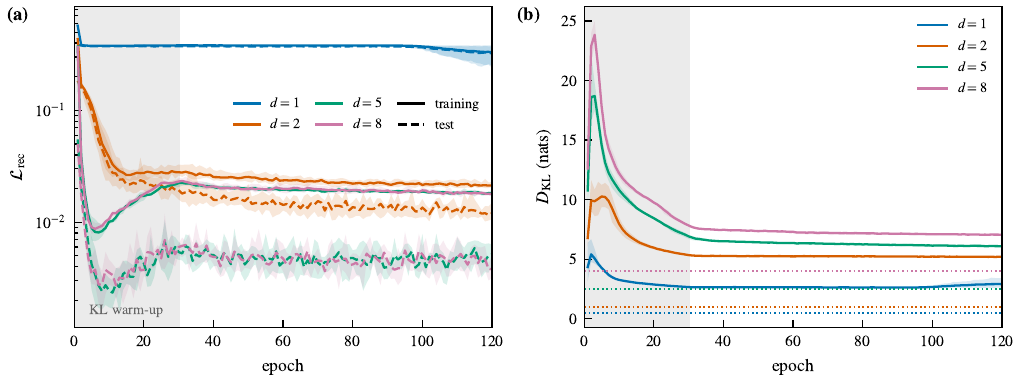}}{\fbox{Upload Figure\_S1.pdf}}
\caption{Training of the five-class VAE for $d=1$, $2$, $5$, $8$ (mean and range over five seeds; grey, KL warm-up). (a)~Training (solid) and test (dashed) reconstruction error. (b)~KL divergence; dotted lines, free-bits floor $0.5d$~nats.}
\label{figS1}
\end{figure*}

\emph{Training curves.} Figure~\ref{figS1} shows the training of the VAE models of Fig.~3 of the main text, on the five-class synthetic set for $d=1$, $2$, $5$ and $8$, with five random seeds each and the settings of Table~\ref{tab:sm_config}. After each epoch, we record two errors. The training error is $\mathcal{L}_{\rm rec}$ averaged over the mini-batches of that epoch, on training footprints decoded from sampled codes $\tilde{\mathbf{z}}=\bm\mu+\bm\sigma\odot\bm\xi$. Together with $\beta D_{\rm KL}$, this is the quantity minimised [Eq.~\eqref{eq:sm_loss}]. The test error $\langle\mathcal{L}_{\rm rec}\rangle$ is then computed with the current network on the $2400$ held-out footprints, decoded from the encoder means $\bm\mu$. The test footprints never change the weights, and the number of epochs is fixed at 120, so the test curve is not used to select the model. The test error after 120 epochs corresponds to the point plotted in Fig.~3(a) of the main text.\par
For $d\geq2$, the training curve lies above the test curve. After 120 epochs, the training and test errors are $0.021$ and $0.012$ for $d=2$, $0.018$ and $0.005$ for $d=5$, and $0.018$ and $0.004$ for $d=8$. This gap is not overfitting, which would give the opposite order. It comes from the sampling noise of the training codes. A sampled code differs from $\bm\mu$ by $\bm\sigma\odot\bm\xi$, and its reconstruction is worse than that of the mean. For $d=1$, the two curves nearly coincide ($0.33$ and $0.32$). The test error falls steadily for $d=2$. For $d=1$, it stays near $0.37$ for most of the training; in two of the five runs it drops to about $0.25$ after epoch 100. For $d=5$ and $d=8$, it drops to about $2.5\times10^{-3}$ within the first twelve epochs, rises to about $7\times10^{-3}$ near epoch 26, while $\beta$ is raised to $\beta_{\max}$ and the KL term pulls the latent codes towards the prior, and then fluctuates between about $3.5\times10^{-3}$ and $6.5\times10^{-3}$. These fluctuations reach about $35\%$ over the last ten epochs because the learning rate is constant. Latent variables beyond the fifth therefore do not lower the error, in agreement with the five independent amplitudes of the synthetic footprints ($a_0$ and modes $n=2$--$5$).\par
\begin{figure*}[h]
\centering
\IfFileExists{Figure_S2.pdf}{\includegraphics[width=\textwidth]{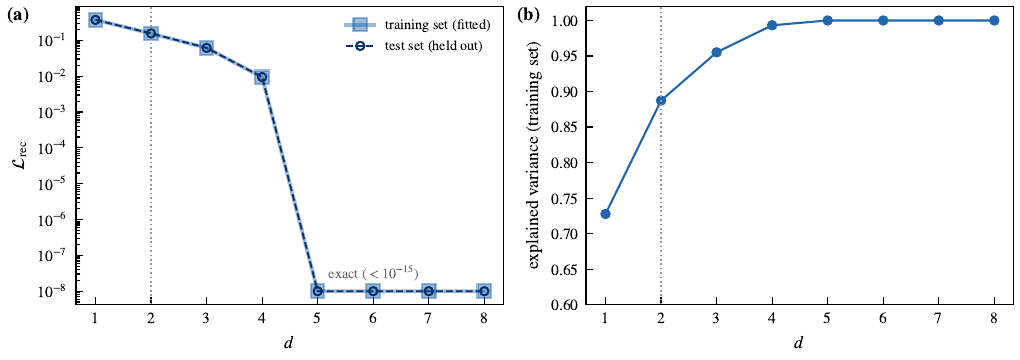}}{\fbox{Upload Figure\_S2.pdf}}
\caption{PCA on the five-class set. (a)~Training (squares) and test (circles) error against $d$; exact values are drawn at $10^{-8}$. (b)~Explained training variance. Dotted line, $d=2$.}
\label{figS2}
\end{figure*}

The KL divergence settles within the first 40 epochs and then changes by less than $0.2\%$ over the last ten epochs for $d\geq2$ [Fig.~\ref{figS1}(b)]. Every KL curve settles above its free-bits floor of $0.5d$~nats, so no latent variable collapses onto the prior. The KL divergences at $d=5$ and $8$, $6.1$ and $7.0$~nats, exceed that at $d=2$, $5.2$~nats, by about $0.3$~nats per additional latent variable on average, less than the free-bits floor: the additional variables add little information.
\emph{PCA.} PCA has no iterative training. The singular value decomposition of the mode-weighted training descriptors gives the optimal linear map at once, so there is no curve against epoch. Its counterpart is the error against $d$ [Fig.~\ref{figS2}]. The errors on the training set, on which PCA is fitted, and on the test set agree within $2\%$ at every $d$ ($0.155$ and $0.156$ at $d=2$), so PCA does not overfit. Both errors vanish at $d=5$, where five components explain all the training variance, against $89\%$ at $d=2$ [Fig.~\ref{figS2}(b)].
\section{Latent-space checks of the five-class models}
\label{sm:checks}
\begin{figure*}[h]
\centering
\IfFileExists{Figure_S3.pdf}{\includegraphics[width=\textwidth]{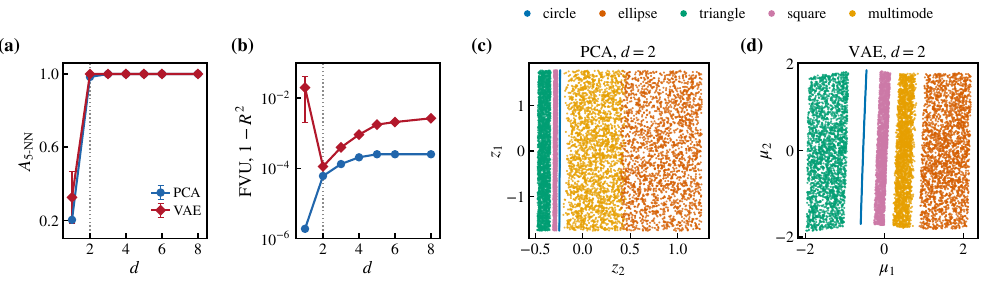}}{\fbox{Upload Figure\_S3.pdf}}
\caption{Latent-space checks of the five-class models. (a)~Class accuracy $A_{5\text{-NN}}$ and (b)~size error $1-R^2$ against $d$ (VAE, mean $\pm$ s.d., five seeds). (c),(d)~Latent planes at $d=2$ for PCA and the VAE, coloured by class.}
\label{figS3}
\end{figure*}

Figure~\ref{figS3} completes Fig.~3 of the main text. At $d=2$, the VAE separates the five classes ($A_{5\text{-NN}}=1.00$, against $0.98$ for PCA) [Fig.~\ref{figS3}(a)], and both methods encode the size equally well, with $1-R^2\approx10^{-4}$ [Fig.~\ref{figS3}(b)]. The latent planes at $d=2$ show the origin of the difference [Fig.~\ref{figS3}(c),(d)]. Circles, triangles and squares all have $a_2=0$ and differ only in the modes $n\geq3$. Along $z_2$  they are pressed into a narrow strip, and the multimode footprints touch the ellipses. The VAE bends its horizontal coordinate instead. Each class occupies its own band, separated from its neighbours by a gap, and the circles, whose only non-zero amplitude is $a_0$, collapse onto a line.

\section{Choice of the circle--ellipse model}
\label{sm:models}
The experimental footprints are encoded with the VAE trained on circles and ellipses only, not with the five-class VAE used in Fig.~3 of the main text. The reason is the range of the training data. In the five-class set, the ellipses have $D_T=0.15$--$0.35$, whereas 48 out of the 49 experimental footprints have $D_T<0.15$. In the circle--ellipse set, $D_T$ covers $0$--$0.35$ without a gap.

\begin{figure*}[h]
\centering
\IfFileExists{Figure_S4.pdf}{\includegraphics[width=\textwidth]{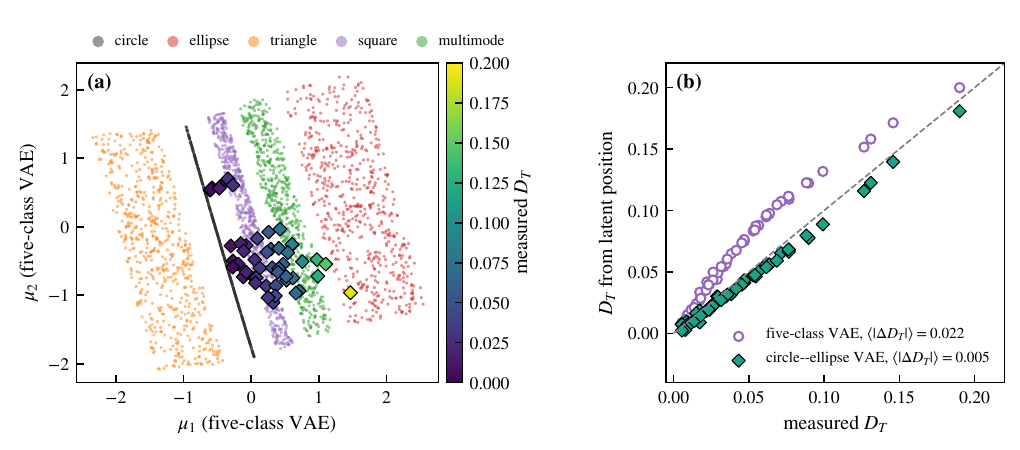}}{\fbox{Upload Figure\_S4.pdf}}
\caption{Five-class VAE on experimental footprints. (a)~Latent plane with 600 synthetic footprints per class (dots) and the 49 experimental footprints (diamonds, coloured by $D_T$). (b)~$D_T$ from the latent position against measured $D_T$ for the five-class (circles) and circle--ellipse (diamonds) VAEs; dashed line, equality.}
\label{figS4}
\end{figure*}

Figure~\ref{figS4}(a) shows the latent plane of the five-class VAE ($d=2$, seed~0) with the 49 experimental footprints, encoded after the same \old{conversion of $a_0$}. The footprints fall between the circles and the ellipses, inside the bands of the square and multimode footprints: assigned to the class of their five nearest synthetic neighbours, 24 would be squares, 16 multimode, 7 circles and only 2 ellipses. In this plane, the first latent variable mixes the elongation with the amplitudes of modes $n=3$--$5$. The order of the footprints is nevertheless preserved: $D_T$ read from the latent position, by a linear fit on the synthetic circles and ellipses, has a rank correlation of $0.999$ with the measured aspect ratio. Its values, however, are biased upwards, with a mean absolute error of $0.022$, four times that of the circle--ellipse VAE, $0.005$ [Fig.~\ref{figS4}(b)]. A model must therefore be trained on the range of shapes that it is used to encode; for droplets on uniaxial wrinkles, these are circles and ellipses of small deformation.

Table~\ref{tab:sm_real} gives the median contour errors of the five-class and circle--ellipse models over all experimental footprints. The five-class VAE is the least accurate model on real footprints at $d=2$. The errors follow Eq.~(13) of the main text: the contour is rebuilt from the decoded amplitudes, including the decoded size $\hat a_0$, with the measured phases. For the circle--ellipse models, PCA returns the size exactly, whereas the VAE decoder returns it with a median error $|\hat a_0-a_0|/a_0=1.6\%$ for the 49 grid footprints and $2.9\%$ for the 19 others. With the measured size kept, the two models agree within $0.1\%$: $0.92\%$ (PCA) and $0.94\%$ (VAE) for the 49 grid footprints, and $2.6\%$ and $2.7\%$ for the 19 others. The 19 other footprints are 14 calibrated camera frames and 5 reference images of isopropyl-alcohol droplets (Sec.~II~A of the main text).
\begin{table}[h]
\caption{Median contour error $E_{\rm rec}$ (\%) [Eq.~(13) of the main text] for experimental footprints.}
\label{tab:sm_real}
\begin{ruledtabular}
\begin{tabular}{lcccccc}
 & \multicolumn{4}{c}{five-class models} & \multicolumn{2}{c}{circle--ellipse models} \\
 & PCA, $d=2$ & VAE, $d=2$ & PCA, $d=5$ & VAE, $d=5$ & PCA, $d=2$ & VAE, $d=2$ \\
\hline
49 grid footprints & $5.7$ & $11.6$ & $0.5$ & $2.7$ & $0.92$ & $2.02$ \\
19 other footprints & $5.3$ & $11.7$ & $1.3$ & $3.9$ & $2.59$ & $4.14$ \\
all 68 footprints & $5.7$ & $11.7$ & $0.6$ & $3.1$ & $1.15$ & $2.51$ \\
\end{tabular}
\end{ruledtabular}
\end{table}

\section{VAE and deterministic autoencoder}
\label{sm:choice}
A deterministic autoencoder (AE) with the same architecture and settings, trained on $\mathcal{L}_{\rm rec}$ alone, retains the same information as the VAE: on the five-class synthetic set at $d=2$, it reaches a test error $\langle\mathcal{L}_{\rm rec}\rangle=0.010$ (VAE: $0.012$) and a five-nearest-neighbour class accuracy of $1.00$ (VAE: $1.00$). Table~\ref{tab:sm_ae} compares the two on the circle--ellipse task of the main text, each trained with five random seeds and read in the same rotated frame. Both give a size coordinate with $R^2=0.9999$. The shape coordinate of the VAE is slightly more linear in $D_T$ and orders the 49 experimental footprints slightly more consistently. Because the prior fixes the scale of the latent plane, the spread of the VAE codes changes by $0.2\%$ between seeds, against $6\%$ for the AE. The differences are small, and the AE would lead to the same conclusions.

\begin{table}[h]
\caption{Circle--ellipse AE and VAE over five seeds (range, or relative s.d.\ of latent spread).}
\label{tab:sm_ae}
\begin{ruledtabular}
\begin{tabular}{lcc}
 & AE & VAE \\
\hline
$R^2$ of $\mu_1$ vs $D_T$ (synthetic) & $0.969$--$0.998$ & $0.996$--$0.9999$ \\
$R^2$ of $\mu_2$ vs $a_0$ (synthetic) & $0.9999$ & $0.9999$ \\
rank corr.\ of $\mu_1$ and $D_T$ (49 experiments) & $0.92$--$0.99$ & $0.98$--$1.00$ \\
seed-to-seed change of latent spread & $6\%$ & $0.2\%$ \\
\end{tabular}
\end{ruledtabular}
\end{table}

\emph{Untrained encoder.} To separate what the descriptor gives from what training adds, we encode the circle--ellipse footprints with untrained networks of the same architecture (uniform initialisation~\cite{glorot2010understanding}, five random seeds) and compare them with the trained circle--ellipse VAE on the $960$ held-out footprints (Table~\ref{tab:sm_untrained}). For each network, the plane is rotated and the linear laws are fitted on the $3840$ training footprints, as for the trained model. Because the descriptor contains $a_0$ and $D_T=a_2/a_0$, the two outputs of an untrained encoder already determine both quantities by a linear fit ($R^2\geq0.98$). They mix them, however: after the rotation that aligns $\mu_2$ with the size, $\mu_1$ still correlates with $a_0$ (up to $0.94$), and it orders the 49 experimental footprints by $D_T$ only for some initialisations. The untrained decoder cannot reconstruct the footprints: its held-out test error is $1.8$, against $0.004$ for the trained VAE. Training thus separates size and elongation into two independent axes and, above all, provides the decoder.

\begin{table}[h]
\caption{Trained and untrained (five seeds, range) circle--ellipse networks on 960 held-out footprints. The experimental rank correlation uses the full-resolution images.}
\label{tab:sm_untrained}
\begin{ruledtabular}
\begin{tabular}{lcc}
 & trained & untrained \\
\hline
$R^2$ of $D_T$ from $(\mu_1,\mu_2)$, linear fit & $0.9999$ & $0.983$--$0.996$ \\
$R^2$ of $a_0$ from $(\mu_1,\mu_2)$, linear fit & $0.9999$ & $0.993$--$0.999$ \\
$R^2$ of $\mu_1$ vs $D_T$ & $0.999$ & $0.10$--$0.99$ \\
$R^2$ of $\mu_2$ vs $a_0$ & $0.9999$ & $0.993$--$0.999$ \\
$|{\rm corr}(\mu_1,a_0)|$ & $0.02$ & $0.03$--$0.94$ \\
rank corr.\ of $\mu_1$ and $D_T$ (49 experiments) & $0.996$ & $-0.37$--$0.99$ \\
held-out test error $\langle\mathcal{L}_{\rm rec}\rangle$ & $0.004$ & $1.77$--$1.89$ \\
\end{tabular}
\end{ruledtabular}
\end{table}

\section{Eight latent variables}
\label{sm:d4}
\begin{figure*}[h]
\centering
\IfFileExists{Figure_S5.pdf}{\includegraphics[width=\textwidth]{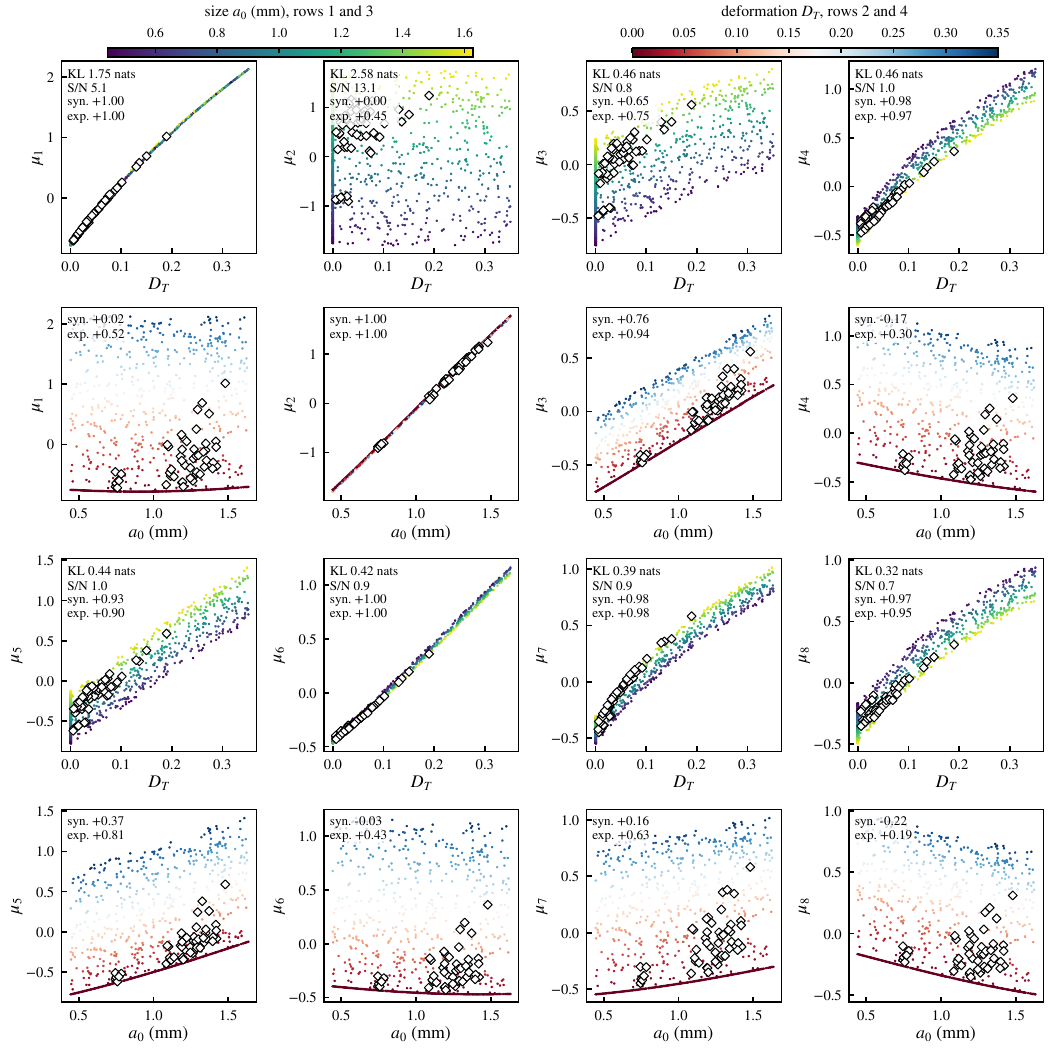}}{\fbox{Upload Figure\_S5.pdf}}
\caption{Circle--ellipse VAE with $d=8$. $\mu_1$--$\mu_8$ against $D_T$ (rows 1, 3; coloured by $a_0$) and $a_0$ (rows 2, 4; coloured by $D_T$) for 960 held-out (points) and 49 experimental (diamonds) footprints. KL, information; S/N, data spread over encoder noise; syn., exp., Pearson correlations.}
\label{figS5}
\end{figure*}

To test whether circles and ellipses need more than two latent variables, we trained the circle--ellipse VAE of the main text with $d=8$, all other settings unchanged (seed~0, the same $80{:}20$ split). Figure~\ref{figS5} plots the eight latent variables against $D_T$ and $a_0$ for the $960$ held-out footprints, as in Fig.~4 of the main text; all numbers below refer to them. The axes are those of the network: $\mu_1$ is the variable that follows the shape and $\mu_2$ the one that follows the size, and $\mu_3$--$\mu_8$ follow in order of decreasing information; the sign of each variable is chosen so that it increases with $D_T$ ($\mu_2$: with $a_0$).

Two variables carry the information: $\mu_1$ follows $D_T$ and $\mu_2$ follows $a_0$. They carry 1.75 and 2.58 nats, and their spread over the data is 5.1 and 13.1 times the encoder noise $\sigma$. The other six carry $0.32$--$0.46$~nats, below the free-bits threshold of $0.5$~nats, and their spread is about equal to their own noise ($0.7\sigma$--$1.1\sigma$). The eight codes lie in a plane: its two principal directions carry $99.9\%$ of their variance. Some of the six weak variables are nevertheless strongly correlated with $D_T$, for example $\mu_6$ (correlation $1.00$). Correlation does not mean information: these variables vary by no more than their own noise, so the decoder cannot use them, and they only repeat $\mu_1$. Circles and ellipses, which have two degrees of freedom, size and elongation, are therefore described by two latent variables, however many are offered, which justifies $d=2$ in the main text.

\section{Training with experimental footprints}
\label{sm:expt}
The models of the main text are trained on synthetic footprints only. To test whether this matters, we retrained the circle--ellipse VAE with $226$ static experimental footprints added to the $4800$ synthetic circles and ellipses, $5026$ footprints in total. The experimental footprints are bright-field images of sessile droplets from three image sets (125, 47 and 54 images), different from the 49 footprints of the main text, which remain a held-out test. Each contact line was found as the smooth closed path of maximal intensity gradient around the droplet in polar coordinates; of the $281$ images, $43$ were rejected automatically (droplet touching the frame, too small, or weak edge) and $12$ after visual inspection of the contours. \old{Because the images were recorded at different and partly unknown magnifications, their sizes are not comparable. Their mean radius $a_0$ (in image pixels) was therefore mapped linearly onto the synthetic range of $12$--$44$~pixels, and only their shapes carry information. The relative amplitudes $a_n/a_0$ are unchanged.} All other settings are those of Sec.~\ref{sm:training}.

Table~\ref{tab:sm_expt} compares the two training sets over five random seeds, in the rotated frame of the main text. Adding the experimental footprints changes none of the results by more than the spread between seeds: the shape coordinate remains linear in $D_T$, the size coordinate in $a_0$, and for the 49 held-out footprints the shape coordinate orders the measured deformation and the size coordinate follows the contact angle as before. Training on synthetic footprints alone is therefore sufficient, and we use it in the main text so that the model never sees an experimental footprint.

\begin{table}[h]
\caption{Circle--ellipse VAE trained on synthetic data (S) and with 226 experimental footprints added (S+E); range over five seeds. Rank correlations use the 49 held-out footprints.}
\label{tab:sm_expt}
\begin{ruledtabular}
\begin{tabular}{lcc}
 & S & S+E \\
\hline
$R^2$ of $\mu_1$ vs $D_T$ (synthetic) & $0.992$--$1.000$ & $0.995$--$1.000$ \\
$R^2$ of $\mu_2$ vs $a_0$ (synthetic) & $0.9999$ & $0.9999$ \\
rank corr.\ of $\mu_1$ and $D_T$ & $0.98$--$1.00$ & $0.99$--$1.00$ \\
rank corr.\ of $\mu_2$ and $\theta_Y^{\rm w}$ & $-0.93$ & $-0.93$ \\
rank corr.\ of $\mu_1$ and $A$ & $0.59$--$0.66$ & $0.60$--$0.71$ \\
\end{tabular}
\end{ruledtabular}
\end{table}

\section{Elongation threshold from the decoder}
\label{sm:threshold}
\begin{figure*}[h]
\centering
\IfFileExists{Figure_S6.pdf}{\includegraphics[width=0.9\textwidth]{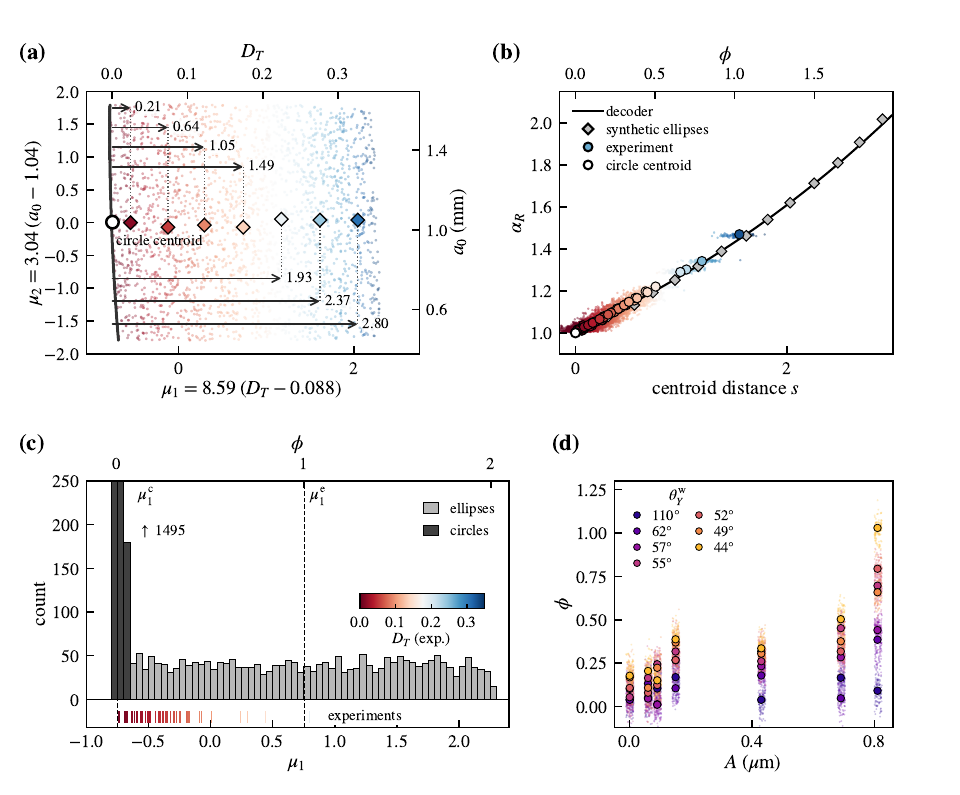}}{\fbox{Upload Figure\_S6.pdf}}
\caption{Elongation threshold from the decoder. (a)~Latent plane: synthetic circles and ellipses, with distances $s$ of binned ellipse centroids (diamonds) from the circle centroid. (b)~$\alpha_R$ against $s$: decoder (line), ellipse centroids (diamonds), experiments (circles) and perturbed copies (dots). (c)~Histogram of $\mu_1$ defining $\phi$ (circle peak truncated); ticks, experiments. (d)~$\phi$ against $A$ for each $\theta_Y^{\rm w}$; small dots, perturbed copies.}
\label{figS6}
\end{figure*}

Figure~\ref{figS6} shows how the elongation threshold of Sec.~IV~D of the main text is read from the latent plane of the circle--ellipse VAE. The synthetic ellipses are binned by $D_T$. The centroids of the bins lie along $\mu_1$, at distances $s$ from the circle centroid that increase with $D_T$ [Fig.~\ref{figS6}(a)]. Decoding latent points along this direction gives the aspect ratio of the decoded footprint as a function of $s$ [Fig.~\ref{figS6}(b), line]. The experimental footprints, placed at their encoded $s$ and measured $\alpha_R$, fall on this decoder curve, and so do their perturbed copies. 

The shape variable $\phi$ uses two reference points on the $\mu_1$ axis [Fig.~\ref{figS6}(c)]. Encoding the 4800 synthetic footprints gives one narrow peak for the 2400 circles, which all have $D_T=0$, and a flat band for the 2400 ellipses, whose $D_T$ is uniform in $0$--$0.35$. The mean positions of the two groups are $\mu_1^{\rm c}=-0.753$ and $\mu_1^{\rm e}=0.753$. Thus $\phi=0$ at the mean circle and $\phi=1$ at the mean synthetic ellipse, $D_T=0.176$. Because $\mu_1$ is linear in $D_T$ [Eq.~(14) of the main text], $\phi\approx D_T/0.176$. For the 49 experimental footprints the two differ by at most $0.07$. All experimental footprints lie between $\phi=0$ and $\phi\approx1$.

\section{Prediction from the substrate parameters}
\label{sm:predict}
To test whether the latent space can predict the footprint on a substrate that it has not seen, we use the 49 droplets of Sec.~IV~D of the main text in a leave-one-out test. For each droplet, we fit a Gaussian-process regression from $(A,\theta_Y^{\rm w})$ to the encoded position $(\mu_1,\mu_2)$ on the other 48 droplets. The kernel is squared-exponential, with separate length scales for $A$ and $\theta_Y^{\rm w}$, plus a white-noise term. We then predict $(\mu_1,\mu_2)$ of the held-out droplet from its substrate parameters alone, decode it with the circle--ellipse VAE, and compare the decoded footprint with the measured one. The size is converted to mm with the linear relation between $\mu_2$ and the measured $a_0$ in mm.\par
\begin{figure*}[h]
\centering
\IfFileExists{Figure_S7.pdf}{\includegraphics[width=0.85\textwidth]{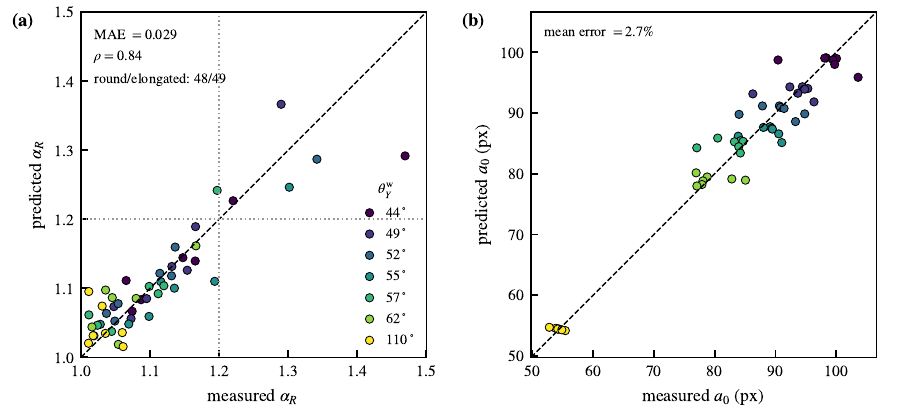}}{\fbox{Upload Figure\_S7.pdf}}
\caption{Leave-one-out prediction from $(A,\theta_Y^{\rm w})$. Predicted against measured (a)~aspect ratio and (b)~size $a_0$, coloured by $\theta_Y^{\rm w}$. Dashed lines, equality; dotted lines, $\alpha_R=1.2$.}
\label{figS7}
\end{figure*}

Figure~\ref{figS7} shows the result. The predicted aspect ratio has a mean absolute error of $0.029$, against a spread of the measured $\alpha_R$ of $1.01$--$1.47$ (standard deviation $0.094$). Its rank correlation with the measured value is $0.84$, and $R^2=0.79$. The predicted size has a mean error of $2.9\%$. With the threshold $\alpha_R=1.2$, 48 of the 49 droplets are assigned to the correct morphology, round or elongated. Two baselines do worse: the nearest neighbour on the $(A,\theta_Y^{\rm w})$ grid (mean absolute error $0.041$, rank correlation $0.73$, size error $4.4\%$) and the mean of the other droplets (mean absolute error $0.069$, size error $15.0\%$). The largest error is at the corner of the grid, $(A,\theta_Y^{\rm w})=(0.81~\mu{\rm m},44^\circ)$, where the prediction is an extrapolation ($\alpha_R=1.29$ predicted, $1.47$ measured). Decoding the encoded positions themselves, without prediction, gives a mean error of $0.005$. The prediction error therefore comes from the interpolation over $(A,\theta_Y^{\rm w})$, not from the decoder.

\section{Five-class models on strongly elongated footprints}
\label{sm:fiveclass_elongated}
\begin{figure}[h]
\centering
\IfFileExists{Figure_S8.pdf}{\includegraphics[width=0.6\columnwidth]{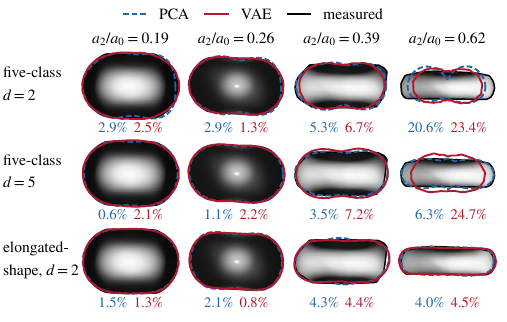}}{\fbox{Upload Figure\_S8.pdf}}
\caption{Four elongated experimental footprints reconstructed by five-class models at $d=2$ (top) and $d=5$ (middle), and by elongated-shape models at $d=2$ (bottom). PCA, blue dashed; VAE, red; measured, black. Numbers, $E_{\rm rec}$ [Eq.~(13) of the main text].}
\label{figS8}
\end{figure}

The ellipse class of the five-class set is the single-mode profile $r(\varphi)=a_0+a_2\cos(2\varphi-\psi_2)$ with $a_2/a_0=0.15$--$0.35$. It contains no higher modes, and above $a_2/a_0=0.2$ its contour develops a waist. Figure~\ref{figS8} applies the five-class models and the elongated-shape models of the main text to the four elongated footprints of Fig.~6(a) of the main text. For the two moderately elongated footprints ($a_2/a_0=0.19$ and $0.26$), the first of them a grid droplet, the five-class models reconstruct the contour within $E_{\rm rec}=1.3$--$2.9\%$ at $d=2$. For $a_2/a_0=0.39$ and $0.62$, both five-class models give $5.3$--$23\%$ at $d=2$ and replace the most elongated footprint by a shorter, pinched shape. At $d=5$, PCA follows these footprints better ($3.5\%$ and $6.3\%$), but the VAE does not ($7.2\%$ and $24.7\%$). The elongated-shape models reconstruct all four footprints within $0.8$--$4.5\%$ at $d=2$.

\section{Synthetic capsules}
\label{sm:capsules}
Strongly elongated experimental footprints follow a capsule shape, two semicircles joined by straight sides, rather than an ellipse. Along the capsule family the Fourier amplitudes depend nonlinearly on the aspect ratio $\alpha_R$. The amplitude $a_4$, for example, first decreases to zero and then grows again as the capsule lengthens, because the sign of mode 4 relative to mode 2 reverses near $a_2/a_0\approx0.28$. To train the elongated-shape models of Sec.~IV~E of the main text, we generated $8000$ synthetic capsules with $\alpha_R$ uniform in $1$--$4$ ($a_2/a_0$ up to $0.7$), mean radius $a_0$ uniform in $12$--$44$~px and random orientation. The family has two variables, size and aspect ratio. The descriptors, the $80{:}20$ split and the network settings are those of Sec.~\ref{sm:training}. The VAE was trained with three seeds, and PCA on the same training set. The test errors are shown in Fig.~6(b),(c) of the main text.

For Fig.~6(d),(e) of the main text, we decoded a regular $7\times7$ grid of latent points spanning the 1st to 99th percentiles of the training codes. A decoded descriptor is counted as an elongated shape when its mode-weighted distance to the nearest training capsule is smaller than the 95th percentile of the same distance for the held-out test capsules. By this criterion, $71\%$ of the grid points decode to elongated shapes for the VAE, against $14\%$ for PCA, whose flat plane leaves the curved family. The remaining VAE points lie in corners of the grid that contain no training data. As in Figs.~4 and 5, the VAE latent plane is rotated such that $\mu_2$ follows the size and $\mu_1$ the shape.
\bibliography{ref}
\bibliographystyle{apsrev4-2}